\PassOptionsToPackage{hypertexnames=false}{hyperref}
\documentclass[]{JFM-FLM_Au}

\lefttitle{R.F.~Katz}
\righttitle{TDEI of a cylindrical core--BMO system}
\title{Tidally driven elliptical instability of the core and basal magma ocean in cylindrical geometry}
\author{Richard F.~Katz\aff{1,2}}
\affiliation{\aff{1}Department of Earth Sciences, Univ.~Oxford, Oxford, UK;
\aff{2}Department of Mathematics, Univ.~Oxford, Oxford, UK.}
\corresau{Richard F.~Katz, richard.katz@earth.ox.ac.uk}

\renewcommand{\vec}[1]{\boldsymbol{#1}}

\newcommand{\rhat}{\hat{\boldsymbol{r}}}
\newcommand{\phat}{\hat{\boldsymbol{\varphi}}}
\newcommand{\zhat}{\hat{\boldsymbol{z}}}
\newcommand{\nhat}{\hat{\boldsymbol{n}}}

\newcommand{\infd}{\text{d}}
\newcommand{\Grad}{\vec{\nabla}}
\newcommand{\Div}{\Grad\cdot}
\newcommand{\delsq}{\nabla^2}
\newcommand{\jump}[1]{\left\llbracket{#1}\right\rrbracket}
\newcommand{\ld}[2]{\frac{D{#1}}{D{#2}}}

\newcommand{\tide}[1]{\Tilde{#1}}
\newcommand{\eig}[1]{\Breve{#1}_j}
\newcommand{\eigtide}[1]{{#1}_\otimes}

\newcommand{\eignoj}[1]{\Breve{#1}}

\newcommand{\cnj}[1]{{#1}^*}

\newcommand{\cc}{\text{c.c.}}
\newcommand{\e}{\text{e}}
\newcommand{\ii}{\text{i}}
\newcommand{\ellipticity}{\mathcal{E}}
\newcommand{\Ei}{\textit{Ei}}
\newcommand{\rot}{\Omega}
\newcommand{\orbit}{n}
\newcommand{\vel}{u}
\newcommand{\grav}{g}
\newcommand{\stress}{\sigma}

\newcommand{\strr}{\varepsilon}
\newcommand{\freq}{\omega}
\newcommand{\Omom}{\mathcal{I}_j}
\newcommand{\eigfreq}{\eignoj{\freq}}
\newcommand{\cR}{\mathcal{R}}
\newcommand{\Ek}{E}
\newcommand{\roc}{\varrho}
\newcommand{\noc}{\mathcal{V}}

\newcommand{\icoef}{h}

\newcommand{\detune}{\Delta}
\newcommand{\eigmatB}{\eig{\mathcal{B}}}
\newcommand{\eigmatC}{\eig{\mathcal{C}}}
\newcommand{\proj}{\mathcal{P}}
\newcommand{\Lop}{\mathcal{L}}
\newcommand{\impratio}{\mathcal{Z}}
\newcommand{\cH}{\mathcal{H}}
\newcommand{\smallsumj}{{\textstyle\sum\limits_j}}
\newcommand{\energyadj}{\eignoj{\mathcal{X}}}
\newcommand{\fasttimemean}{\mathcal{M}_t}
\newcommand{\av}{\textrm{av}}
\newcommand{\plus}{^{(+)}}
\newcommand{\minu}{^{(-)}}
\newcommand{\subharm}{\textrm{sh}}
\newcommand{\rf}{\textrm{ref}}
\newcommand{\dyn}{\textrm{dyn}}
\newcommand{\eq}{\textrm{eq}}
\newcommand{\net}{\textrm{net}}
\newcommand{\bulk}{\textrm{bulk}}
\newcommand{\wall}{\textrm{wall}}

\newcommand{\transpose}{\textrm{T}}
\newcommand{\dissrate}{\mathcal{D}}
\newcommand{\iface}{\mathcal{I}}
\newcommand{\psicrit}{\psi_\wedge}
\begin{document}
\maketitle

\begin{abstract}
    Lunar tides in Earth's core are a possible power source for the geodynamo. Classical models of tidal instability treat the core as a single fluid bounded by a solid mantle. For much of Earth history, however, the core was likely overlain by a lighter basal magma ocean (BMO), forming a stably stratified two-layer system. I ask how the BMO and its deformable interface with the core affect tidally driven elliptical instability. The axial uniformity of the core tide motivates the choice of concentric, infinite cylinders. I retain the Coriolis force and recover the tidal resonance identified by \citet{Kiernan26}. I compare inviscid growth with viscous damping for eigenmode pairs that resonate parametrically with the tide, focusing on the subharmonic case. Core-mode pairs require the least ellipticity to overcome viscous damping and grow far from tidal resonance. Near tidal resonance, BMO and interfacial pairs overcome stronger damping and outgrow core pairs by two orders of magnitude. Along an illustrative Earth--Moon spin--orbit history, at least one mode family is unstable throughout, but the fastest-growing family changes as the BMO thins. The results show how lunar tides inject power into core--BMO motions, but not whether those motions yield a turbulence capable of dynamo action.
\end{abstract}


\section{Introduction}
\label{sec:intro}

Dynamo action in Earth's core is currently driven by heat loss, inner-core solidification, and the associated compositional convection \citep{Olson07}.  Palaeomagnetic evidence indicates that the field was already present about 3.5~billion years ago (Ga) \citep{biggin2011palaeomagnetism, nichols2024possible}, well before the inferred onset of inner-core solidification \citep{bono2019young}. What powered the earlier dynamo remains uncertain. One hypothesis is that lunar tides transferred spin--orbit energy into turbulent motion in the core through elliptical instability \citep{kerswell1994tidal, cebron2012}. However, for a core whose tidal deformation is imposed by the overlying solid mantle, \citet{vidal2026did} found that tidal forcing was too weak to excite elliptical instability after about 3.25~Ga. 

During the long interval before the appearance of the solid inner core, the liquid core was probably enclosed in a less dense envelope of low-viscosity silicate liquid---the basal magma ocean (BMO) \citep{labrosse2007crystallizing}.  This immiscible layer suppressed heat loss from the core by latent-heat buffering \citep{laneuville2018crystallization}, but provided a readily deformable liquid--liquid interface between the core and BMO. \citet{Kiernan26} modelled this system, identified a geophysically accessible tidal resonance, and proposed that the amplified tide could excite inertial waves through elliptical instability \citep{LeReun2019}. For a similar instability forced by precession, \cite{mishra2026magnetic} show that a flow dominated by inertial waves can amplify a weak magnetic field. If tidal instability produces a similar flow in the core \citep{grannan2016}, it could provide a route for transferring spin--orbit energy from the Earth--Moon system to the geodynamo \citep{malkus1994energy, reddy2018turbulent}.

\citet{Kiernan26} assessed the likelihood of instability using a threshold from single-fluid models. This leaves open questions of which modes resonate in the core--BMO system, how strongly viscosity damps those modes, and what magnitude of tidal forcing is needed to overcome damping and drive instability growth. Here I address these questions by modelling the tidally driven elliptical instability (TDEI) of the core--BMO system. TDEI belongs to a broader class of planetary and stellar flows driven by the spin--orbit forcings of libration, precession and tides \citep{lebars2015flows}. It can occur when a columnar vortex is distorted by a differentially rotating strain field \citep[and refs.~therein]{kerswell2002elliptical}. Applications to planetary cores have incorporated additional physics, including stratification and magnetohydrodynamics, using global mode-coupling calculations \citep{kerswell1994tidal} and local WKB analyses \citep{cebron2012}.  Classical cylindrical models describe the instability's growth through resonant coupling between Kelvin modes \citep{gledzer1992instability, kerswell1993elliptical, kerswell1995viscous}. I draw on results from one-fluid cylindrical models by \citet{eloy2003elliptic} below.

\citet{Kiernan26} showed that within the core of their spherical two-fluid model, the inviscid tidal flow is exactly the classical elliptical vortex. This result closely links the core--BMO tidal problem to previous work on the elliptical instability. The tidal flow is independent of the axial coordinate ($z$), motivating an analysis in the geometry of an infinite cylinder. Although the cylinder is a poor approximation of the shape of most planetary bodies, it is a convenient geometry for laboratory experiments, which could potentially replicate the two-layer dynamics of the core--BMO system. Motivated by these points, and to avoid the linear coupling of spherical harmonics arising from the Coriolis force, I develop a theory for TDEI in an infinite cylinder, with the core and BMO occupying concentric regions (Fig.~\ref{fig:domain}). The axial direction is aligned with the planetary spin vector and normal to the orbital plane of a moon---also modelled as an infinite cylinder---that is in a circular orbit. The lunar gravity generates a quadrupolar tidal potential that perturbs the radial self-gravity of the axisymmetric reference state.

The strategy for analysing this hydrodynamic system is to decompose the inviscid solution into a static part, a forced tidal mode, and a set of oscillatory eigenmodes. Suitable pairs of eigenmodes can enter a triadic resonance with the tidal mode \citep{kerswell2002elliptical}. The oscillatory eigenmodes comprise the canonical inertial modes of the core \citep{gledzer1992instability}, inertial modes of the BMO, and interfacial modes associated with global flow patterns. There is also a purely growing mode that is the two-layer analogue of the self-gravitational varicose instability of \citet[\S{III}]{chandrasekhar1953gravitational}. I exclude this mode because it is unrelated to the elliptical instability. I analyse the triadic resonance as a parametric instability to obtain inviscid growth rates, then estimate viscous damping to determine net growth rates. Finally, I restrict attention to subharmonic self-pairings to investigate how BMO thickness affects susceptibility to TDEI.

The BMO allows the tide itself to resonate and introduces modes absent from a single-fluid core. In the rotating cylinder, I recover the tidal resonance identified by \citet{Kiernan26} and find that approaching it can change which modes grow fastest. Core pairs can grow under a relatively weak tide because they are generally the least damped (and the BMO can partially shield them from viscous dissipation). BMO and interfacial pairs couple more strongly to the tide but also damp more rapidly. Near resonance, the amplified tide can overcome that damping, allowing these pairs to outgrow the core pairs. An illustrative Earth history shows how this balance can shift as the BMO thins and the orbit evolves.

The manuscript is organised as follows. In \S\ref{sec:posing}, I define the physical problem, establish dimensionless parameters, and introduce the solution expansion. In \S\ref{sec:solving}, I derive the reference state, tidal mode and eigenmodes, calculate parametric growth and viscous damping, and examine net growth under subharmonic conditions. I discuss the results in \S\ref{sec:discussion} and contextualise them using a parameterised spin--orbit--BMO history.  I conclude in \S\ref{sec:conclusions} with a summary of the key outcomes and the questions they raise.

\section{Posing the problem}
\label{sec:posing}

In this section I develop the boundary conditions and forcing, followed by the governing equations and their control parameters, and finally the series expansion of the dependent fields.

\subsection{Domain, boundary conditions and tidal potential} 
\label{sec:domain-bcs-tidal-pot}

\begin{figure}
    \centering
    \includegraphics[width=0.6\linewidth]{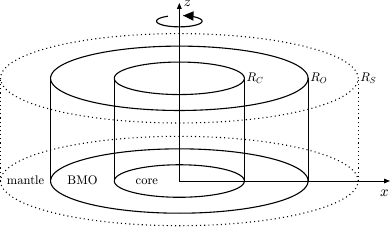}
    \caption{A section of the cylindrical domain, which extends to $\pm\infty$ in the $z$ direction. Azimuth $\varphi$ is measured from the $x$~axis in a right-handed sense around the $z$~axis.  The core--BMO interface has dimensional radius $r=R_C$ in the reference configuration;  the BMO--mantle interface has dimensional radius $r=R_O$. The solid mantle is treated as immobile and rigid here. When the system is in the reference state, the gravity vector points radially inward.}
    \label{fig:domain}
\end{figure}

The domain is an infinite, rigid cylinder of uniform radius $R_O$, shown in Figure~\ref{fig:domain}. Its axis is aligned with the $z$ axis of a cylindrical coordinate system $\vec{r} = (r,\varphi,z)$ with unit vectors $\rhat,\phat,\zhat$. The cylinder rotates with dimensional angular velocity $\vec{\rot}_E = \rot_E\zhat$ relative to an inertial reference frame. The frame defined by the coordinate system co-rotates with the cylinder.

In the rotating frame, a reference hydrostatic state has zero flow velocity ($\vec{\vel}=\vec{0}$), radially inward gravitational force per unit mass ($\vec{\grav} = -g\rhat$), and radially outward centrifugal force per unit mass ($r\rot_E^2\rhat$). In that state, the cylinder of radius $R_C$ marks the interface between the fluid of the core (radii $r<R_C$, density $\rho_C$, kinematic viscosity $\nu_C$) and the fluid of the basal magma ocean ($r>R_C$, $\rho_O$, $\nu_O$). For departures from this reference state, velocity is non-zero and the core--BMO interface has a position
\begin{equation}
    \label{eq:interface-position}
    r_C(\varphi,z,t) = R_C + \eta(\varphi,z,t),
\end{equation}
where I consider small variations, $|\eta| \ll R_C$. The boundary and interface conditions are
\begin{subequations}
    \label{eq:boundary-conditions-dimensional}
    \begin{align}
        \label{eq:nopenetration-bc-dimensional}
        \vec{\vel} &= \vec{0} \quad\text{at }r=R_O,\\
        \jump{\vec{\vel}} &= \vec{0} \quad\text{at }r=r_C,\\
        \label{eq:stress-bc-dimensional}
        \jump{\vec{\stress}}\nhat &= \vec{0} \quad\text{at }r=r_C,\\
        \label{eq:kinematic-bc-dimensional}
        \partial_t\eta + \vec{\vel}\cdot\Grad\eta &= \vec{\vel}\cdot\rhat  \quad\text{at }r=r_C,
    \end{align}
\end{subequations}
where $\vec{\stress}$ is the stress tensor and $\nhat$ is an outward-pointing unit normal to the interface. I define the jump in a quantity $q$ across the core--BMO interface as $\jump{q} \equiv q(r_C^+) - q(r_C^-)$.

Deviations from the reference state are driven by a quadrupolar tidal potential, expressed in the rotating frame as 
\begin{equation}
    \Psi(r,\varphi,t) = \tfrac{1}{2}\psi_M \left({r}/{R_C}\right)^2\e^{2\ii[\varphi - \varphi_M(t)]} + \cc,
\end{equation}
where $\psi_M$ is the tidal-potential amplitude at $r=R_C$ and $\varphi_M(t)$ is the azimuthal position of the orbiting moon---an infinite cylinder in this (admittedly peculiar) planetary system.  Following a standard convention for tidal potentials, I choose the sign of $\Psi$ such that the force per unit mass it generates is $+\Grad\Psi$. 

If the moon's circular orbit has angular velocity $\orbit_M\zhat$ in the inertial frame, then 
\begin{equation}
    \varphi_M(t) = (\orbit_M - \rot_E)t \equiv -\freq_M t,
\end{equation}
where $\freq_M$ is the signed relative frequency. The moon’s angular velocity in the rotating frame is $-\freq_M$. The tidal frequency is $2|\freq_M|$.

\subsection{Governing equations and control parameters}
\label{sec:governing-eqns}

Both core and BMO flows are incompressible and, neglecting viscous forces, satisfy Euler's momentum equation in a rotating frame. The gravitational force satisfies Poisson's equation.  I express these governing equations in terms of dimensionless symbols, defined using a spatial scale of $R_C$, a density scale of $\rho_C$, and a characteristic gravitational timescale $(\pi G\rho_C)^{-1/2}$. This obtains
\begin{subequations}
    \label{eq:euler-poisson-nd-governing}
    \begin{align}
        \label{eq:euler-nd-governing}
        \ld{\vec{\vel}}{t}  + 2\rot\zhat\times\vec{\vel} &= -\frac{\Grad p}{\rho} + \vec{\grav} + \rot^2 r\rhat + \psi\Grad\tide{\Psi}, 
        \qquad \Div\vec{\vel} = 0\\
        \Div\vec{\grav} &= -4\rho.
    \end{align}
\end{subequations}
with tidal potential
\begin{equation}
    \tide{\Psi}(r,\varphi,t) = \tfrac{1}{2}r^2\e^{2\ii[\varphi + \freq t]} + \cc.
\end{equation}
All symbols are now dimensionless, with constants defined as
\begin{subequations}
    \begin{align}
        \rot &\equiv \rot_E(\pi G\rho_C)^{-1/2},\\
        \label{eq:density-branches-nd}
        \rho &\equiv \begin{cases}
            1 & r < r_C,\\
            \rho_O/\rho_C\equiv\roc & r_C < r < R_O/R_C \equiv \cR,
        \end{cases} \\
        \psi &\equiv \psi_M/(\pi G\rho_CR_C^2),\\
        \freq &\equiv \rot(1-n) \quad\text{and}\quad 
        \orbit \equiv \orbit_M/\rot_E.
    \end{align}
\end{subequations}
The last line above defines the dimensionless relative frequency and the dimensionless orbital frequency.  Both are signed quantities. Table~\ref{tab:dimensionless-parameters} provides a list of dimensionless parameters and reference values. Figures use reference values unless otherwise noted.

\begin{table}
    \centering
    \begin{tabular}{@{}lcccc@{}}
        \toprule
        Name & Symbol & Definition & Reference value(s) & Typical range \\
        \hline
        Wall radius & $\cR$   & $R_O/R_C$  & $1.05,\,1.005$ & $[1,\,1.2]$ \\
        Density ratio & $\roc$  & $\rho_O/\rho_C$  & $0.5$  & $[0.5,\,0.7]$ \\
        Ekman number & $\Ek$  & $\nu_C/(|\rot_E|R_C^2)$ & $10^{-15}$  &  \\
        Viscosity ratio & $\noc$  & $\nu_O/\nu_C$  & $20$  & $[1,\,100]$ \\
        Spin frequency & $\rot$  & $\rot_E/\sqrt{\pi G\rho_C}$  & $0.08$ & \\
        Orbit frequency & $\orbit$ & $\orbit_M/\rot_E$  & $0$ & \\
        Relative frequency & $\freq$ & $(\rot_E-\orbit_M)/\sqrt{\pi G\rho_C}$    & $0.08$ & \\
        Forcing magnitude & $\psi$  & $\psi_M/(\pi G\rho_C R_C^2)$ &        & $0<\psi\ll1$ \\
        \bottomrule
    \end{tabular}
    \caption{Dimensionless parameters. The signed relative frequency $\freq=\rot(1-\orbit)$ is not an independent control parameter. Calculations for figures use reference values unless otherwise stated.}
    \label{tab:dimensionless-parameters}
\end{table}

\subsection{A series expansion}
\label{sec:series-expansion}

I expand each unknown quantity $q$ into a reference state $q_0$ plus a tidal contribution denoted $\tide{q}$, plus a perturbation $\eignoj{q}$. These have coefficients of magnitudes $1\gg\psi\gg\epsilon,$ respectively. I linearise in the perturbation amplitude $\epsilon$ and retain the effect of the basic tide to first order in $\psi$. Recalling that the reference state has zero velocity, the series are
\begin{subequations}
    \label{eq:series-expansion}
    \begin{align}
        r_C(\varphi,z,t) &= 1 + \psi\tide{\eta}(\varphi,z,t) + \epsilon\eignoj{\eta}(\varphi,z,t) + \epsilon\psi\eigtide{\eta}(\varphi,z,t), \\
        \vec{\vel}(\vec{r},t) &= \vec{0} + \psi\tide{\vec{\vel}}(\vec{r},t) + \epsilon\eignoj{\vec{\vel}}(\vec{r},t) + \epsilon\psi\eigtide{\vec{\vel}}(\vec{r},t),\\
        \rho(\vec{r},t) &= \rho_0(\vec{r}) + \psi\tide{\rho}(\vec{r},t) + \epsilon\eignoj{\rho}(\vec{r},t) + \epsilon\psi\eigtide{\rho}(\vec{r},t),\\
        \vec{\grav}(\vec{r},t) &= \vec{\grav}_0(\vec{r}) + \psi\tide{\vec{\grav}}(\vec{r},t) + \epsilon\eignoj{\vec{\grav}}(\vec{r},t) + \epsilon\psi\eigtide{\vec{\grav}}(\vec{r},t).
    \end{align}
\end{subequations}
The mixed term $\epsilon\psi\eigtide{q}$ is retained in each expansion. Its field $\eigtide{q}$ is eliminated by the solvability condition in the resonance calculation below. 

The perturbation entry $\eignoj{q}$ is a sum of complex eigenmodes $\eig{q}$ and their conjugates, with complex amplitudes $a_j(\tau)$ that vary with a distinct elapsed time $\tau$. In particular, 
\begin{equation}
    \label{eq:growing-modes-set}
    \eignoj{q} = \frac{1}{2}\sum_j
    \left[a_j(\tau)\eig{q}(\vec{r},t) + \cc\right].
\end{equation}
For each mode index $j$, the amplitude $a_j(\tau)$ is identical for all eigenmode fields, e.g., $\eig{\vec{\vel}},\,\eig{\eta},\,\eig{\vec{\grav}}$.  And whereas the perturbation $\eignoj{q}$ is pure real, the eigenmode fields $\eig{q}$ are complex. Anticipating resonance between the tidal mode and a set of eigenmodes, I look for amplitude evolution on the slow time $\tau\equiv \psi t$.

\section{Solving the problem}
\label{sec:solving}

Equations governing the four entries in the expansion~\eqref{eq:series-expansion} are derived by substituting it into equations~\eqref{eq:euler-poisson-nd-governing} and collecting terms by powers of $\psi$ and $\epsilon$: first the static part at $O(1)$, then the tide at $O(\psi)$, then natural oscillations at $O(\epsilon)$, and finally the parametric instability at $O(\psi\epsilon)$. Terms in $\psi^2$ and $\epsilon^2$ are neglected throughout.

\subsection{The static reference state}
\label{sec:reference-state}

The reference state has zero velocity and axisymmetric pressure and gravity. The core--BMO interface is cylindrical at $r=1$.  Poisson's equation reduces to $\infd_r rg_0(r) = 4\rho_0 r$ and, with conditions $g_0(0)=0$ and $\jump{g_0}=0$, yields $g_0(r) = 2\rho_0 r + 2(1-\rho_0)/r$. Consistent with \eqref{eq:density-branches-nd} in the reference state, $\rho_0$ is unity in the core ($r<1$) and $\roc$ in the BMO ($1<r<\cR$). Hence $g_0$ evaluates to $2r$ within the core.  Using this gravity, equation~\eqref{eq:euler-nd-governing} with $\vec{\vel}_0=\vec{0}$ and pressure continuity at $r=1$, I obtain the radial pressure gradient
\begin{equation}
    \label{eq:reference-pressure-gradient}
    \infd_r p_0 = -\rho_0 r (2-\rot^2) + 2\rho_0(1-\rho_0)(r^2-1)/r.
\end{equation}
This evaluates to $-r(2-\rot^2)$ within the core.  

In the perturbation equations that follow, all jumps are evaluated across the reference interface at $r=1$, so I omit the subscript $1$ from $\jump{q}$.

\subsection{The tidally forced mode}
\label{sec:tidal-mode}

Tidally forced displacements of the interface are $O(\psi)$ perturbations, $r_C = 1 + \psi\tide{\eta}(\varphi,z,t)$. This perturbation is sufficiently small that the mass redistribution $\tide{\rho}$ can be collapsed onto a surface at $r=1$,
\begin{equation}
    \tide{\rho}(\vec{r},t) = (1-\roc)\tide{\eta} \,\delta(r-1),
\end{equation}
where $\delta$ is the dimensionless Dirac delta function and $\roc$ is the dimensionless ratio $\rho_O/\rho_C$.  With this density perturbation, the $O(\psi)$ governing balance becomes
\begin{subequations}
    \label{eq:euler-poisson-nd-governing-tide}
    \begin{align}
        \label{eq:euler-nd-governing-tide}
        \partial_t\tide{\vec{\vel}}  + 2\rot\zhat\times\tide{\vec{\vel}} &= \Grad\left(\tide{\Psi} - \tide{\Phi} - \tide{p}/\rho_0\right), 
        \qquad \Div\tide{\vec{\vel}} = 0\\
        \label{eq:poisson-nd-governing-tide}
        \delsq\tide{\Phi} &= 4(1-\roc)\tide{\eta} \,\delta(r-1),   
    \end{align}
\end{subequations}
where I define the self-gravitational potential $\tide{\Phi}$ such that $\tide{\vec{\grav}} = -\Grad\tide{\Phi}$. 

This system is linear with a forcing that is independent of $z$. I therefore propose a separable solution of the form $\tide{q}(r,\varphi,t) = \tfrac{1}{2}\tide{Q}(r)\e^{2\ii(\varphi + \freq t)} + \cc$, where $\cc$ represents the complex conjugate. I write the phase of each tidal harmonic as $2s(\varphi+\freq t)$, with $s=+1$ for the displayed term and $s=-1$ for its complex conjugate. I solve for the $s=+1$ profile below. Substitution of this ansatz into equations~\eqref{eq:euler-poisson-nd-governing-tide} gives four equations governing the radial functions: $\tide{F}(r)$ for gravitational potential, $\tide{U}(r)$ for the radial velocity component, $\tide{V}(r)$ for the azimuthal component, and $\tide{P}(r)$ for pressure.

The gravitational potential must be regular at $r=0$, continuous at $r=1$, and zero for $r\to\infty$. These conditions yield a solution to \eqref{eq:poisson-nd-governing-tide} of
\begin{equation}
    \label{eq:tide-soln-grav-pot}
    \tide{F}(r) = -(1-\roc)\tide{\icoef}\begin{cases}
        r^2 & r\le 1,\\
        r^{-2} & r>1,
    \end{cases}
\end{equation}
where $\tide{\icoef}$ is the complex scalar amplitude of the interface displacement $\tide{\eta}$, yet to be determined.

Regularity at the origin also constrains $\tide{U}$ and $\tide{V}$, leading to solutions
\begin{subequations}
    \label{eq:tide-soln-vel-pres}
    \begin{align}
        \tide{U}(r) &= \begin{cases}
            \tide{a}r & r\le 1,\\
            \tide{b}r + \tide{c}/r^3 & 1<r<\cR,
        \end{cases}\\
        \label{eq:tide-soln-vel-pres-V}
        \tide{V}(r) &= \ii\begin{cases}
            \tide{a}r & r\le 1,\\
            \tide{b}r - \tide{c}/r^3 & 1<r<\cR,
        \end{cases}\\
        \label{eq:tide-soln-pressure}
        \tide{P}(r) &= \rho_0\left[r^2 - \tide{F} + r\left(\ii\rot\tide{U} - \freq\tide{V}\right)\right].        
    \end{align}
\end{subequations}
All that remains in solving for the tidal flow is to determine the complex constants $\tide{a},\,\tide{b},\,\tide{c},\,\tide{\icoef}$.

Boundary conditions~\eqref{eq:boundary-conditions-dimensional}, after being non-dimensionalised, reduced for consistency with inviscid flow, and cast in terms of radial functions, become
\begin{equation}
    \label{eq:boundary-conditions-nd-tide}
    \tide{U}(\cR) = 0,\quad 
    \jump{\tide{U}} = 0, \quad
    \jump{\tide{\icoef}\infd_rp_0 + \tide{P}} = 0,\quad
    2\ii\freq\tide{\icoef} - \tide{U}(1) = 0.
\end{equation}
These provide four constraints on the coefficients $\tide{a},\,\tide{b},\,\tide{c},\,\tide{\icoef}$. Using solutions \eqref{eq:tide-soln-grav-pot} and \eqref{eq:tide-soln-vel-pres}, I write the coupled algebraic system \eqref{eq:boundary-conditions-nd-tide} as $\tide{\mathbf{M}}\,\tide{\mathbf{x}} = \tide{\boldsymbol{\Upsilon}}$, where $\tide{\mathbf{x}} \equiv \left[\tide{a},\,\tide{b},\,\tide{c},\,\tide{\icoef}\right]^\transpose$ are the unknowns and
\begin{equation}
    \tide{\mathbf{M}}\equiv \begin{bmatrix}
        0 & \cR^4 & 1 & 0 \\
        -1 & 1 & 1 & 0 \\
        -\ii(\rot-\freq)  & \ii\roc(\rot-\freq) & \ii\roc(\rot+\freq) & \zeta \\
        -1 & 0 & 0 & 2\ii\freq 
    \end{bmatrix}, \qquad
    \tide{\boldsymbol{\Upsilon}} \equiv 
    \begin{bmatrix}0\\0\\1-\roc\\0\end{bmatrix}.
\end{equation}
Here $\zeta\equiv(1-\roc)(2-\rot^2)-(1-\roc)^2$ is the net restoring coefficient of the core--BMO interface. The first term combines the restoring effect of the reference gravity with the opposing centrifugal contribution; the second is the reduction in restoring stiffness due to the self-gravity perturbation.

\begin{figure}
    \centering
    \includegraphics [width=0.9\linewidth] {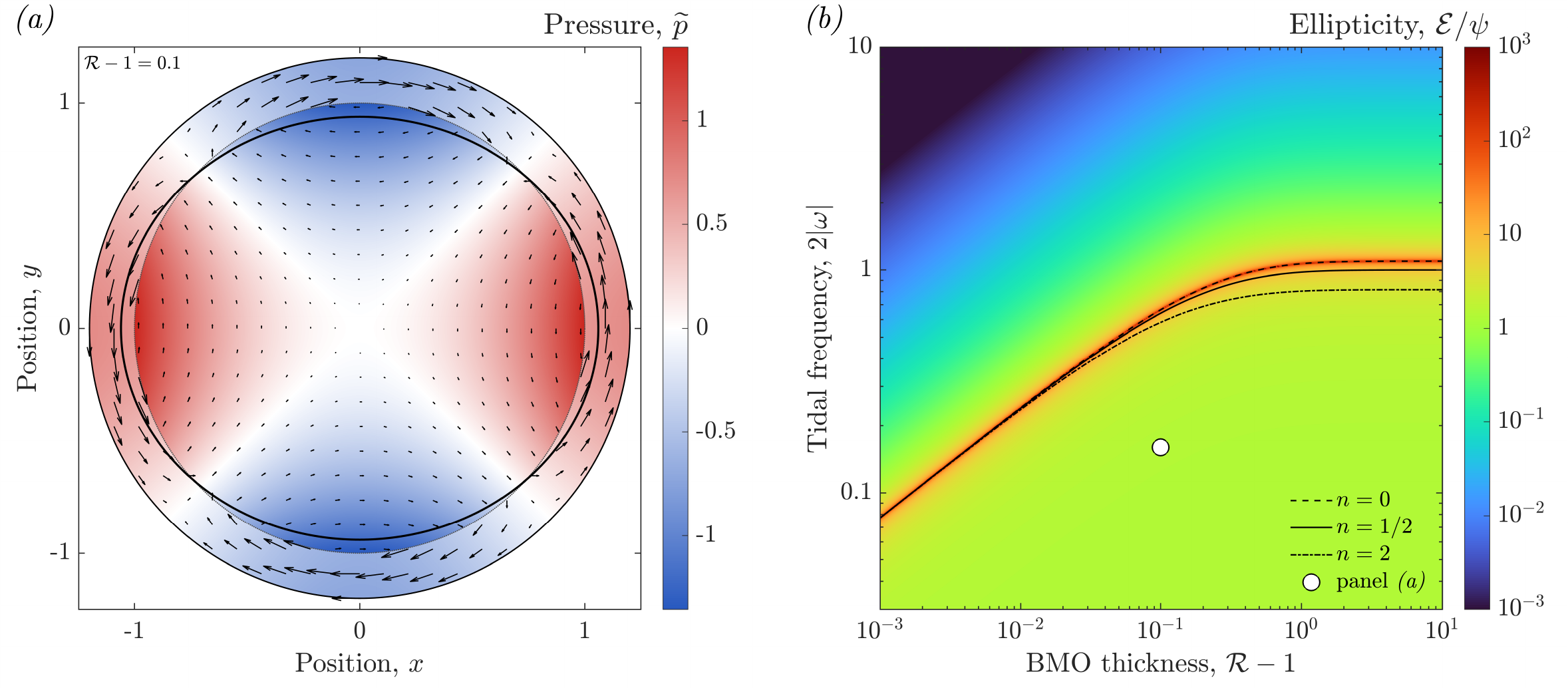}
    \caption{Tidally forced flow and interface deformation. \textit{(a)} Pressure $\tide{p}$ (colour) and velocity $\tide{\vec{\vel}}$ (arrows), per unit tidal strength, at $t=0$, $\rot=0.08$, $\orbit=0$ and $\cR=1.1$. Arrows share one velocity scale. The dotted circle marks the reference interface. For visibility, the BMO thickness is exaggerated by a factor of $2$ and the interface deformation is independently enlarged to an illustrative ellipse with semi-axes $1\pm0.06$. Fields are evaluated on the reference cylinders; both exaggerations are for display only. \textit{(b)} Colour shows the linear ellipticity response $\ellipticity/\psi = 2|\tide{\icoef}|$ versus BMO thickness $\cR-1$ and tidal frequency $2|\freq|$. Black dashed, solid and dash-dotted curves mark inviscid resonance, $\det\tide{\mathbf{M}}=0$, for $\orbit=0$, $1/2$ and $2$, respectively; the circle identifies the parameters of panel~\textit{(a)}.}
    \label{fig:tidal-flow-figure}
\end{figure}

The solution for the coefficient array $\tide{\mathbf{x}}$ is
\begin{subequations}
    \label{eq:tide-soln-coefs}
    \begin{align}
        \begin{bmatrix}\tide{a}\\\tide{b}\\\tide{c}\\\tide{\icoef}
        \end{bmatrix} &= \frac{1-\roc}{\det\tide{\mathbf{M}}}
        \begin{bmatrix}
           2\ii\freq(\cR^4-1) \\ -2\ii\freq \\ 
           2\ii\freq\cR^4 \\ \cR^4-1
        \end{bmatrix},\qquad \text{with}\\
        \det\tide{\mathbf{M}} &= (\cR^4-1) \left[\zeta + 2(1-\roc)\freq(\rot-\freq)\right]- 4\roc\cR^4\freq^2.          
    \end{align}
\end{subequations}
The first two rows give $\tide{c}=-\cR^4\tide{b}$ and $\tide{a}=\tide{b}+\tide{c}$. Substitution into the BMO azimuthal velocity of \eqref{eq:tide-soln-vel-pres-V} in the thin-BMO limit gives
\begin{equation}
    \label{eq:tidal-bmo-scaling-thickness}
    \tide{V}(r)\sim-\frac{\ii\tide{a}}{2(\cR-1)},\qquad 1<r<\cR,\quad \cR\to1.
\end{equation}
Thus, for a given radial velocity at the interface, the azimuthal flow in the BMO scales inversely with BMO thickness.

Figure~\ref{fig:tidal-flow-figure}a shows a snapshot of the tidal-flow solution at $t=0$, when the Moon has a phase $\varphi_M = 0$. The calculation uses a dimensionless BMO thickness of 10\% of the core radius, but the plot exaggerates its thickness by a factor of two for visibility. The core--BMO interface (black line) is plotted with an exaggerated displacement to distinguish it from the dotted circle with $r=1$.  The flow is identical in character to the core--BMO tidal flow in a spherical cavity \citep{Kiernan26}. 

The true ellipticity $\ellipticity$ of the core--BMO boundary is given by the difference of squares of the semi-major and semi-minor axes, divided by the sum of their squares; for small ellipticity, this approximates to $2\psi|\tide{\icoef}|$. Figure~\ref{fig:tidal-flow-figure}b is a map of the normalised ellipticity as a function of BMO thickness and tidal frequency (with $n=0$).  The red feature is a resonance trend that also appeared in the spherical, no-Coriolis theory of \cite{Kiernan26}.

The exact resonance occurs at the parametric conditions that give $\det\tide{\mathbf{M}}=0$. For an interface-restoring force $\zeta>0$, there are two natural resonance frequencies,
\begin{equation}
    \freq_\wedge^\pm(\roc,\rot,\cR) = \frac{(1-\roc)\rot \pm\sqrt{(1-\roc)^2\rot^2 + 2\mathcal{A}\zeta}} {2\mathcal{A}}, \qquad \mathcal{A}\equiv 1+\roc+\frac{2\roc}{\cR^4-1}.
\end{equation}
Using $\freq = \rot(1-\orbit)$, this can be recast into a resonant dimensionless spin frequency,
\begin{equation}
    \label{eq:tidal-resonant-spin-freq}
    \rot_\wedge^\pm(\roc,\orbit,\cR) = \pm \sqrt{
    \frac{1-\roc^2}
    {2\mathcal{A}(1-\orbit)^2 + (1-\roc)(2\orbit-1)}}.
\end{equation}
Only points on this resonance curve satisfying $\rot_\wedge^2<1+\roc$ are considered, consistent with the assumption $\zeta>0$. The core--BMO system resonates when the relative frequency is equal to a resonance frequency of the forced system, $\freq = \freq_\wedge^\pm(\roc,\rot,\cR)$, or when $\rot=\rot_\wedge^\pm (\roc, \orbit, \cR)$.

The result \eqref{eq:tidal-resonant-spin-freq} can be used to give a simple expression for the ellipticity
\begin{equation}
    \label{eq:tidal-ellipticity}
    \ellipticity \sim \frac{2\psi}{1+\roc}\left|1-\frac{\rot^2}{\rot_\wedge^2}\right|^{-1}
\end{equation}
that is valid when interface displacement is much smaller than the thickness of the BMO, $\psi|\tide{\icoef}| \ll\cR-1$. For $\freq\to0$ at fixed $\rot$, the ellipticity approaches that of the equilibrium tide, $\ellipticity_\text{eq} \sim 2\psi(1-\roc)/\zeta,$ where $\zeta$ is the interface net restoring coefficient.  

\subsection{The oscillatory eigenmodes}
\label{sec:eigenmodes}

I next turn to calculating the family of oscillatory eigenmodes of the unforced system. I leave aside the long-wavelength axisymmetric gravitational instability noted in \S\ref{sec:intro}. These modes are indexed by $j$ and have frequencies $\eig{\freq}$ that are pure real. They satisfy the linearised governing equations 
\begin{subequations}
    \label{eq:euler-poisson-nd-governing-eig}
    \begin{align}
        \label{eq:euler-nd-governing-eig}
        \partial_t\eig{\vec{\vel}}  + 2\rot\zhat\times\eig{\vec{\vel}} &= -\Grad\left(\eig{\Phi} + \eig{p}/\rho_0\right), 
        \qquad \Div\eig{\vec{\vel}} = 0\\
        \label{eq:poisson-nd-governing-eig}
        \delsq\eig{\Phi} &= 4(1-\roc)\eig{\eta} \,\delta(r-1).   
    \end{align}
\end{subequations}
This unforced linear system has a set of complex eigenmode solutions of the form 
\begin{equation}
    \label{eq:eigenmode-ansatz}
    \eig{q}(\boldsymbol{r},t) = \eig{Q}(r)\e^{\ii(m\varphi + kz - \eig{\freq}t)}.
\end{equation}
This ansatz introduces an integer azimuthal wavenumber $m$, a continuous axial wavenumber $k$, and an eigenfrequency $\eig{\freq}(m,k)$. For now, I suppress mode indices on $m$ and $k$.  For $m>0$, positive eigenfrequencies correspond to an eastward-travelling phase. The full set of fields for each mode requires radial functions for gravitational potential $\eignoj{F}_j$, velocity components $\eignoj{U}_j,\, \eignoj{V}_j,\, \eignoj{W}_j$, pressure $\eignoj{P}_j$, and interface displacement $\eignoj{\icoef}_j$.

Substituting the ansatz~\eqref{eq:eigenmode-ansatz} into Poisson's equation~\eqref{eq:poisson-nd-governing-eig} gives a modified parametric Bessel equation that is homogeneous except at $r=1$. I restrict attention to eigenmodes with nonzero axial wavenumber, $k_j\ne0$, in which case the solution is
\begin{equation}
    \label{eq:soln-gravity-eig}
    \eignoj{F}_j(r) = -4(1-\roc)\eignoj{\icoef}_j
    \begin{cases}
        I_m(|k_j|r)K_m(|k_j|), & r\le 1,\\
        I_m(|k_j|)K_m(|k_j|r), & r>1.
    \end{cases}
\end{equation}
where $I_m$ and $K_m$ are modified, order-$m$ Bessel functions of the first and second kind, respectively.

Equations~\eqref{eq:euler-nd-governing-eig}, combined with the ansatz, lead to a Bessel-type equation for $\eig{W}(r)$ with parameter 
\begin{equation}
    \label{eq:bessel-wavenumber-def}
    \kappa_j^2 \equiv |k_j|^2(\Omom^2 - 1), \qquad\text{with}\quad\Omom\equiv 2\rot/\eig{\freq}.
\end{equation}
There are two branches of solutions.
\begin{subequations}
    \begin{align}
        0<|\eig{\freq}|<2|\Omega|
        \quad\rightarrow\quad
        \Omom^2 > 1 \quad\rightarrow\quad \kappa_j&\textrm{ is real (subinertial)}\\
        |\eig{\freq}|>2|\Omega|
        \quad\rightarrow\quad
        0 < \Omom^2 < 1 \quad\rightarrow\quad \kappa_j&\textrm{ is imaginary (superinertial)}        
    \end{align}
\end{subequations}
On the subinertial branch with real $\kappa_j$, the solutions $\eig{W}(r)$ comprise order-$m$ Bessel functions of the first and second kind.  This is the regime where inertial waves are found.  Instead on the superinertial branch, $\kappa_j$ is imaginary and solutions comprise the modified order-$m$ Bessel functions. This superinertial regime excludes inertial waves but includes interfacial waves. I exclude from consideration the cases of $\eig{\freq}=0$ and $\eig{\freq}=\pm 2\Omega$. The solution is
\begin{equation}
    \label{eq:eigmode-soln-W}
    \eig{W}(r) = \begin{cases}
       \begin{cases}
           \eig{a}J_m(\kappa_j r) &  r \le 1, \\
           \eig{b}J_m(\kappa_j r) + \eig{c}Y_m(\kappa_j r) & 1 < r < \cR
       \end{cases} & \textrm{subinertial, $\kappa_j$ real,}\\[4mm]
       \begin{cases}
           \eig{a}I_m(\mu_j r) &  r \le 1, \\
           \eig{b}I_m(\mu_j r) + \eig{c}K_m(\mu_j r) & 1 < r < \cR
       \end{cases} & \textrm{superinertial, }\mu_j\equiv -\ii\kappa_j \textrm{ real}.
    \end{cases}
\end{equation}
The other velocity-component functions are reconstructed by
\begin{equation}
    \label{eq:eigmode-soln-UV}
    \eig{U}(r) = \frac{\ii}{(\Omom^2-1)k_j}\left(\infd_r - \Omom \frac{m}{r}\right)\eig{W},\quad
    \eig{V}(r) = \frac{\Omom}{(\Omom^2-1)k_j}\left(\infd_r - \Omom^{-1}\frac{m}{r}\right)\eig{W},
\end{equation}
and the pressure function by $\eig{P}(r) = \rho_0 \left[\eig{\freq} \eig{W}/k_j - \eig{F}\right]$.  These solutions contain four unknown, complex coefficients, $\eig{a},\,\eig{b}, \,\eig{c},\,\eig{\icoef}$, as for the tidal case in \S\ref{sec:tidal-mode}. And as in that case, the boundary conditions provide the four constraints. The conditions are nearly identical to \eqref{eq:boundary-conditions-nd-tide},
\begin{equation}
    \label{eq:boundary-conditions-nd-eig}
    \eig{U}(\cR) = 0,\quad 
    \jump{\eig{U}} = 0, \quad
    \jump{\eig{\icoef}\infd_rp_0 + \eig{P}} = 0,\quad
    \ii\eig{\freq}\eig{\icoef} + \eig{U}(1) = 0,
\end{equation}
differing only in the kinematic condition. The boundary-condition system can be written $\eig{\mathbf{M}}\, \eig{\mathbf{x}} = \boldsymbol{0}$, where $\eig{\mathbf{x}} \equiv \left[\eig{a},\,\eig{b}, \,\eig{c},\,\eig{\icoef}\right]^\transpose$ are the unknowns. The boundary-condition matrix $\eig{\mathbf{M}}$ is given in Appendix~\ref{sec:eig-bc-matrix}. Non-trivial solutions exist where $\det\eig{\mathbf{M}} = 0$ and this equation gives rise to the dispersion relation $\eig{\freq}(m_j,k_j)$ in implicit form. 

\begin{figure}
    \centering
    \includegraphics [width=\linewidth] {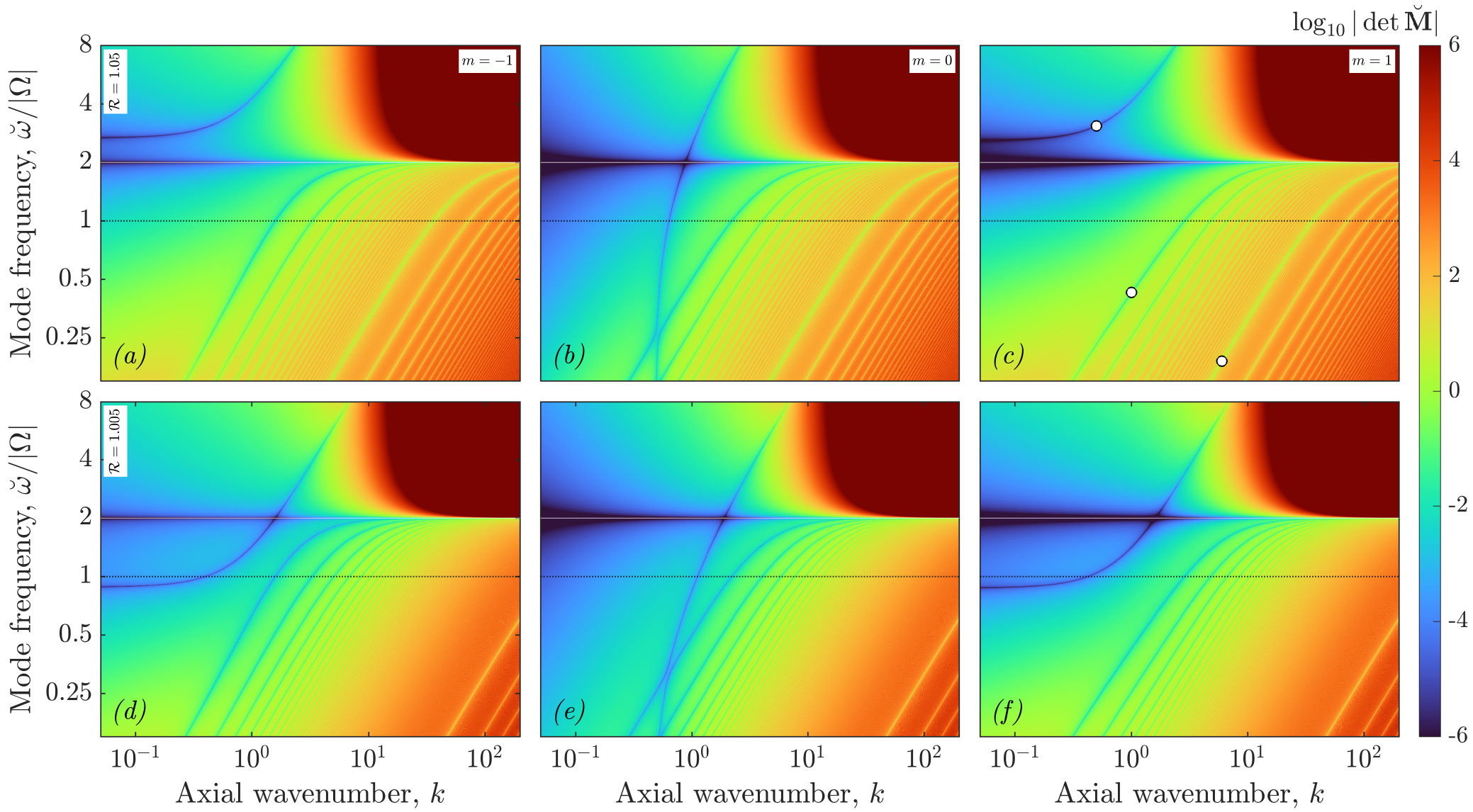}
    \caption{Eigenmode dispersion maps. Colour shows $\log_{10} |\det\eig{\mathbf{M}}|$ versus axial wavenumber $k$ and normalised eigenfrequency $\eigfreq/|\rot|$. The top and bottom rows have $\cR=1.05$ and $1.005$, respectively; columns have $m=-1,0,1$ from left to right. Eigenmode branches satisfy $\det\eig{\mathbf{M}}=0$. Thin white solid lines mark the inertial limit, $\eigfreq/|\rot|=2$; black dotted lines mark the subharmonic frequency, $\eigfreq/|\rot|=1$, corresponding to half the tidal frequency. The white circles in panel~\textit{(c)} identify the three modes shown in figure~\ref{fig:eigenmode-slices}.}
    \label{fig:determinant-maps}
\end{figure}

Figure~\ref{fig:determinant-maps} shows maps of the determinant of the boundary-condition matrix for the eigenmode calculation (Appendix~\ref{sec:eig-bc-matrix}) for three values of $m$ (columns) and two values of $\cR$ (rows). Deep valleys of $\log_{10} |\det\eignoj{M}|$ correspond to roots, where the matrix is singular and an eigenmode exists. The white line at $\eigfreq/|\rot|=2$ marks the upper edge of the inertial range for the positive frequencies shown. In general, inertial modes require $|\eigfreq|<2|\rot|$. This indicates that the root branch that exists at least partly at $\eignoj{\freq}/ |\rot|>2$ is an interfacial mode, whereas the root branches that are confined to $\eignoj{\freq}/ |\rot|<2$ are inertial modes of the core or BMO. The determinant becomes small near the inertial limit because the Bessel representation degenerates there; the horizontal band does not represent an eigenmode branch.

An important behaviour that is evident in Figure~\ref{fig:determinant-maps} is the movement of the interfacial branch with BMO thickness.  Considering $m=1$ and comparing $\cR=1.05$ in panel~(c) with $\cR=1.005$ in panel~(f), the interfacial branch descends across $\eignoj{\freq} /|\rot|=2$ into the inertial regime, and even crosses the subharmonic frequency, $\eignoj{\freq} /|\rot|=1$. For decreasing BMO thickness, the subharmonic crossing for $|m|=1$ occurs when $\cR = \cR_\subharm$, where
\begin{equation}
    \label{eq:critical-bmo-thickness}
    \cR_\subharm \sim 1 + \frac{\roc\rot^2(1-\orbit)^2}{(1-\roc)(2\roc-\rot^2)}
\end{equation}
for $k\to0$ and to leading order in $\cR-1$ (the denominator is the corresponding limit of the eigenmode interface coefficient of restoration, $\eig{\zeta}$). This subharmonic crossing will be important below. Larger-$|m|$ interfacial branches cross the subharmonic frequency at even smaller values of $\cR$.

Another important change that occurs as $\cR-1 \to 0$ is that the roots corresponding to inertial modes of the BMO move to larger $k$. These root branches appear as prominent diagonals in Fig.~\ref{fig:determinant-maps}a--c at large $k$ and small $\eignoj{\freq}$. In panels~d--f, they have moved off the side of the plot (whereas the roots of the core modes are  nearly unchanged). This dependence arises because BMO modes are approximately quantised by the BMO thickness; for the gravest mode, $\kappa_j(\cR-1)\sim\pi$ and using \eqref{eq:bessel-wavenumber-def}, $k_j \propto 1/(\cR-1)$ where $j$ is any BMO mode.  I use this dependence to distinguish the BMO modes. 

\begin{figure}
    \centering
    \includegraphics[width=\linewidth]{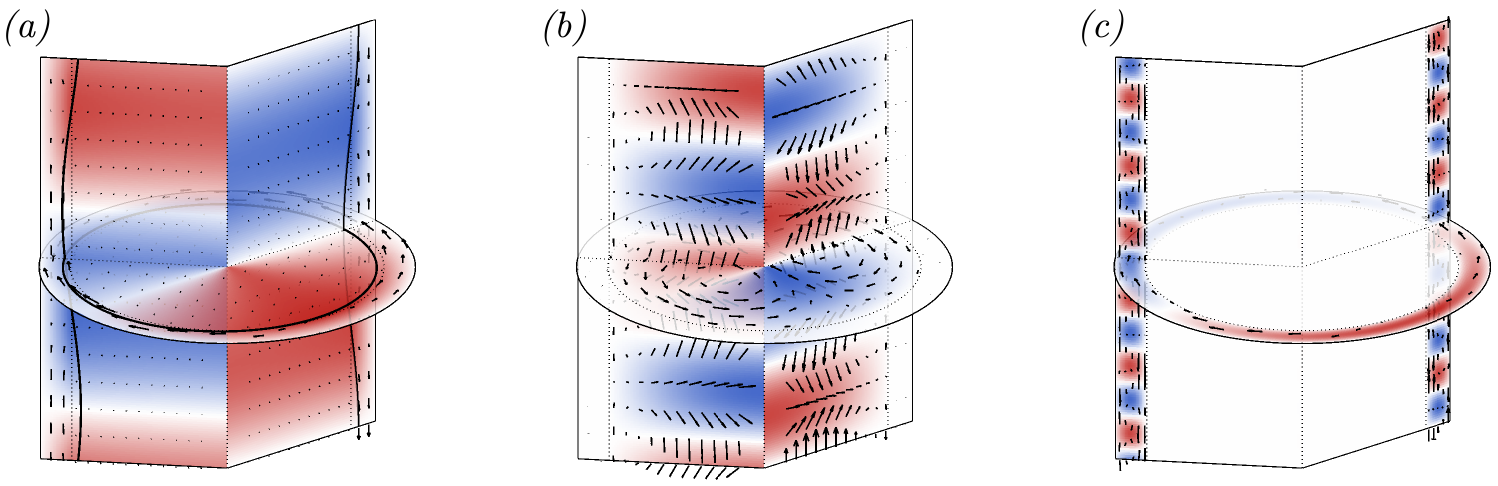}
    \caption{Eigenmode velocity fields at $t=0$ for $m=1$ and $\cR=1.05$. \textit{(a)} Interfacial mode, $(k,\,\eigfreq/|\rot|)=(0.5,\,3.08334)$; \textit{(b)} core mode, $(1,\,0.42816)$; \textit{(c)} BMO mode, $(6,\,0.18961)$. The three modes are marked by white circles in figure~\ref{fig:determinant-maps}. Colour shows radial component $\eig{\vec{\vel}}\cdot\rhat$ and arrows show the velocity projected onto each slice, with separate colour and arrow scales for each panel (white is always zero). Panels~\textit{(a,b)} span $-2\pi\le z\le2\pi$, one interfacial wavelength, while panel~\textit{(c)} spans $-\pi\le z\le\pi$. The BMO thickness is exaggerated by a factor of $4$; fields are evaluated at the physical radii. Dotted lines mark the reference interface and slice intersections. The solid black curves near $r=1$ in~\textit{(a)} show the displaced interface, scaled for display to a peak displacement of $6\%$ of the core radius.}
    \label{fig:eigenmode-slices}
\end{figure}

There is evidence in the determinant maps for three distinct classes of eigenmode.  To illustrate these classes, three roots with $m=1$ are selected in Fig.~\ref{fig:determinant-maps}c. The modal flow fields associated with these roots are plotted in the three panels of Figure~\ref{fig:eigenmode-slices}. Panel~(a) depicts the interfacial eigenmode at $k=0.5$.  The radial component (colour) shows that the flow is strong throughout the core and BMO. The heavy black line plots the interface displacement (exaggerated for visibility). Panels~(b) and (c) depict core and BMO modes, respectively.  These modes are confined to their respective regions, with an effectively undisplaced core--BMO boundary. 

\subsection{Parametric resonance of inviscid eigenmode sets}
\label{sec:parametric-resonance}

To access the coupling between the tidal mode and the eigenmodes, I consider the governing balance at $O(\psi\epsilon)$.  The eigenmodes in the set \eqref{eq:growing-modes-set} have amplitudes $a_j(\tau)$. These evolve on the slow timescale $\tau=\psi t$ and hence enter the governing balance at $O(\psi\epsilon)$.  Using \eqref{eq:series-expansion} in \eqref{eq:euler-poisson-nd-governing}, removing the hydrostatic (\S\ref{sec:reference-state}), tidal (\S\ref{sec:tidal-mode}) and eigenmode (\S\ref{sec:eigenmodes}) balances, dropping terms of $O(\psi^2)$ and $O(\epsilon^2)$, and separating $\eigtide{q}$ terms to the left-hand side gives
\begin{subequations}
    \label{eq:governing-nd-psi-eps}
    \begin{align}
        \label{eq:euler-nd-psi-eps}
        \partial_t \eigtide{\vec{\vel}} + 2\rot\zhat \times \eigtide{\vec{\vel}} + \rho_0^{-1}\Grad \eigtide{\Pi} &= -\left(\partial_\tau \eignoj{\vec{\vel}} + \eignoj{\vec{F}}\right), \\ \label{eq:poisson-nd-psi-eps}
        \delsq\eigtide{\Phi} - 4(1-\roc)\eigtide{\eta}\delta(r-1) &= -4(1-\roc) \eignoj{\eta} \tide\eta\delta'(r-1),
    \end{align}
\end{subequations}
where $\Div\eigtide{\vec{\vel}}=0$, the reduced pressure is $\eigtide{\Pi} \equiv \eigtide{p} + \rho_0\eigtide{\Phi}$, and $\delta'$ is the derivative of the Dirac delta function. The latter arises in a Taylor expansion about $r=1$ of the density \eqref{eq:density-branches-nd}.  Incompressibility and momentum balance hold in each fluid subdomain, whereas Poisson applies across the full domain. The velocity boundary conditions \eqref{eq:boundary-conditions-dimensional} expressed at $O(\psi\epsilon)$ and sorted by type of term are
\begin{subequations}
    \label{eq:bcs-nd-psi-eps}
    \begin{gather}
        \rhat\cdot \eigtide{\vec{\vel}}(\cR)=0,\quad \jump{\rhat\cdot\eigtide{\vec{\vel}}}=\jump{\eignoj{G}}, \\ 
        \label{eq:stress-cont-psi-eps}
        \jump{\eigtide{\Pi} - \rho_0\eigtide{\Phi} + \eigtide{\eta}\infd_rp_0} = -\jump{\eignoj{\eta} \partial_r\tide{p} + \tide{\eta} \partial_r\eignoj{p} + \tide{\eta}\eignoj{\eta}\,\infd_{rr}p_0},\\  
        \label{eq:bcs-nd-psi-eps-kinematic} \partial_t\eigtide{\eta} - \eigtide{\vec{\vel}}\cdot\rhat = -\left(\partial_\tau \eignoj{\eta} + \eignoj{G}\right)  \quad\textrm{on }r=1^-,
    \end{gather}
\end{subequations}
where I have eliminated the pressure in favour of $\eigtide{\Pi}$. Equations \eqref{eq:governing-nd-psi-eps} and \eqref{eq:bcs-nd-psi-eps} are written in terms of the interaction brackets
\begin{subequations}
    \label{eq:interaction-brackets-def}
    \begin{align}
        \eignoj{\vec{F}} &\equiv \tide{\vec{\vel}} \cdot\Grad\eignoj{\vec{\vel}} + \eignoj{\vec{\vel}} \cdot\Grad\tide{\vec{\vel}},\\
        \eignoj{G} &\equiv \left[\tide{\vec{\vel}} \cdot\Grad\eignoj{\eta} + \eignoj{\vec{\vel}} \cdot\Grad\tide{\eta} - \eignoj{\eta} \partial_r\tide{\vel}_r - \tide{\eta}\partial_r\eignoj{\vel}_{r}\right]_{r=1^\pm}.
    \end{align}
\end{subequations}
The former captures the interaction of the tidal and eigenmode flows; the latter is the one-sided kinematic forcing at the interface. Its jump $\jump{\eignoj{G}}$ determines the difference in mixed-order radial-velocity $\eigtide{\vec{\vel}} \cdot\rhat$ across the reference cylinder at $r=1$.

\subsubsection{The amplitude equation}

The next step is to isolate and solve for amplitudes $a_j(\tau)$. To this end I substitute \eqref{eq:growing-modes-set} into \eqref{eq:euler-nd-psi-eps} and kinematic boundary condition \eqref{eq:bcs-nd-psi-eps-kinematic}.  This gives
\begin{subequations}
    \label{eq:amplitude-primitive}
    \begin{align}
        \label{eq:amplitude-primitive-vel}
        \smallsumj\left[\dot{a}_j \eig{\vec{\vel}} + \cnj{\dot{a}_j} \cnj{\eig{\vec{\vel}}} \right] + \smallsumj \left[a_j\eig{\vec{F}} + \cnj{a}_j\cnj{\eig{\vec{F}}}\right] &= - 2\left(\partial_t\eigtide{\vec{\vel}} + 2\rot\zhat\times\eigtide{\vec{\vel}} + \rho_0^{-1}\Grad\eigtide{\Pi} \right),\\
        \label{eq:amplitude-primitive-interface}
        \smallsumj \left[\dot{a}_j\eig{\eta} + \cnj{\dot{a}_j}\cnj{\eig{\eta}}\right] + \smallsumj\left[a_j\eig{G} + \cnj{a}_j \cnj{\eig{G}}\right] &=  2\left( \eigtide{\vec{\vel}} \cdot\rhat - \partial_t \eigtide{\eta}\right)\quad\textrm{at }r=1^-.
    \end{align}
\end{subequations}
where $\dot{a}_j \equiv \infd a_j/\infd \tau$ for the slow time $\tau$. 

The forced tidal mode can drive secular growth by coupling to a perturbation composed of eigenmodes in the bulk (via $\eignoj{\vec{F}}$) and at the moving interface (via $\eignoj{G}$). Any net energy gained by the perturbation comes from the tide, not from the mixed-order correction $\eigtide{q}$. Conservation of perturbation energy in the unforced problem enables a projection in which the terms linear in the correction (which I denote $\Lop \eigtide{q}$) combine into a fast-time derivative. For a bounded correction, this derivative averages to zero at fixed slow time, leaving the resonant tidal interaction to drive the slow evolution of the eigenmodes. 

On the basis of this argument, I posit a resonant adjoint projection $\proj$ onto the eigenmode with index $i$. The projection acts linearly on the complete set of bulk and boundary equations and has three properties. First, $\proj\left( \Lop\eigtide{q} \right)=0$ for a correction bounded in fast time at fixed $\tau$---the terms linear in the correction make no net contribution to the resonant balance. Second, in the slow-time terms, the projection selects mode $i$ with unit weight and gives zero for every other retained mode. Third, in those same terms, it gives zero for the complex conjugate of every retained mode. A derivation of the detailed form of the projection $\proj$ is in Appendix~\ref{sec:projection}.

Applying the projection to the $O(\psi\epsilon)$ system converts the equations \eqref{eq:amplitude-primitive} into the amplitude equation for the growth rate of the eigenmode $i$,
\begin{equation}
    \label{eq:amplitude-equation}
    \dot{a}_i = -\sum_j\left[D_{ij}a_j + C_{ij}\cnj{a}_j\right],
\end{equation}
The amplitude equation for $\cnj{\dot{a}}_i$ follows by conjugating \eqref{eq:amplitude-equation}.

The matrices $D_{ij}$ and $C_{ij}$ represent direct and conjugate coupling with the tidal mode, respectively. Their explicit form is derived from the projection $\proj$ and is hence obtained in Appendix~\ref{sec:projection}.  I next consider which sets of eigenmodes can together form a resonant perturbation.

\subsubsection{Mode-selection criteria} 
\label{sec:selection-criteria}

\begin{figure}
    \centering
    \includegraphics[width=\linewidth]{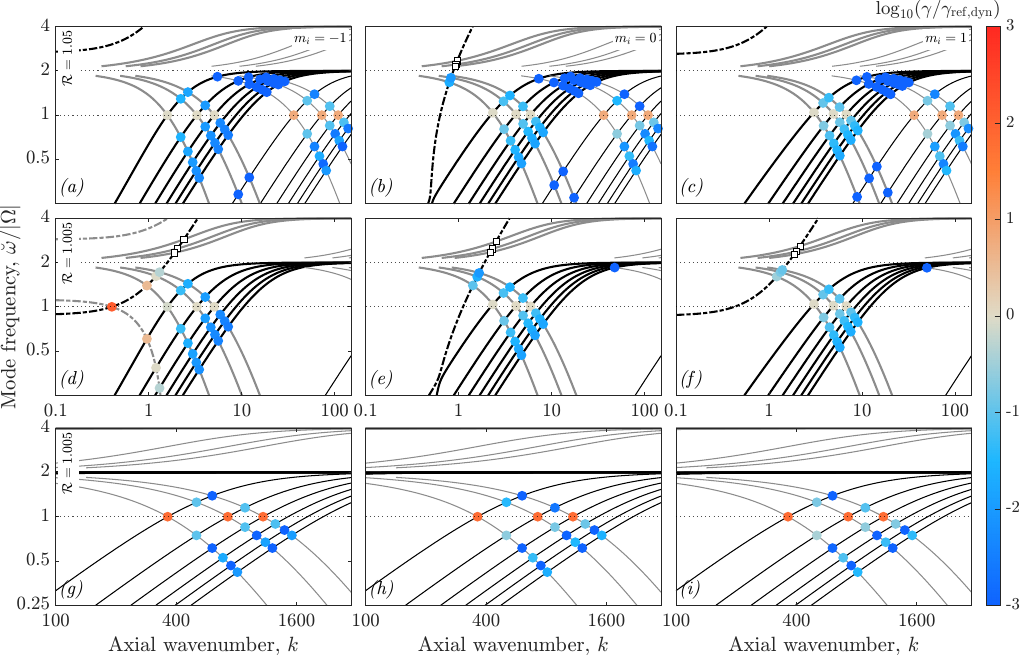}
    \caption{Conjugate mode selection \eqref{eq:mode-selection-conjugate} and inviscid growth rates \eqref{eq:inviscid-growth-rate}. Top row shows $\cR=1.05$; middle and bottom rows show $\cR=1.005$. The upper two rows span $0.1\leq |k|\leq150$, while the bottom row shows the higher-wavenumber range $100\leq |k|\leq3000$. Columns show $m_i=-1,0,1$ from left to right, as in Fig.~\ref{fig:determinant-maps}. All panels use $\orbit=0$ and $s=-1$ to highlight subharmonic resonance. Black curves are the primary branches, plotted at $(|k_i|,\,\eigfreq_i/|\rot|)$. Grey curves are the partner branches with $m_j=-2-m_i$ and $k_j=-k_i$, plotted at $(|k_j|,\,(2\freq-\eigfreq_j)/|\rot|)$. Both signs of $\eigfreq_j$ are included, but only positive plotted ordinates are shown. Thus a black--grey intersection satisfies $\eigfreq_i+\eigfreq_j=2\freq$. Thick solid, thin solid and dash-dotted curves denote core, BMO and interfacial branches, respectively. Up to six low-order branches of each inertial family are shown per colour; only core and BMO branches are traced for the bottom row. Dotted lines mark the subharmonic frequency and the inertial limit. White squares mark crossings with zero inviscid growth. Circles mark growing pairs and are coloured by $\log_{10} (\gamma/\gamma_{\rf,\dyn})$, where $\gamma_{\rf,\dyn} \equiv (9/16) \ellipticity|\rot|$ is the short-wavelength cylindrical reference rate \citep{kerswell2002elliptical}, evaluated using the dynamic ellipticity $\ellipticity$ of the tidal mode at the relevant parametric conditions. }
    \label{fig:selection-criteria}
\end{figure}

From here on, I consider only potentially resonant pairs.  The linear, unforced  equations \eqref{eq:euler-poisson-nd-governing-eig} are invariant to translations in $\varphi$, $z$ and $t$. Therefore the projection onto eigenmode $i$ uses its conjugate Fourier factor $\exp\left[-\ii(m_i\varphi + k_iz - \eigfreq_i t)\right]$. I can anticipate the phase of the Fourier factor arising from the projection of the coupling product of eigenmode~$j$ and the tidal mode onto test mode~$i$. For direct coupling, this phase is $$(m_j+2s-m_i)\varphi + (k_j - k_i)z + (\eigfreq_i-\eigfreq_j + 2s\freq)t,$$ where $s = \pm1$ is the sign of the tidal harmonic (for conjugate coupling, replace mode $j$ by its complex conjugate). Applying spatial Fourier orthogonality to this product gives the necessary conditions for resonant interaction, 
\begin{subequations}
    \label{eq:mode-selection-criteria}
    \begin{align}
       \label{eq:mode-selection-direct}
       m_i = m_j + 2s \quad &\text{and} \quad k_i=k_j \quad &\textrm{(by direct coupling)},\\
       \label{eq:mode-selection-conjugate}
       m_i = -m_j + 2s \quad &\text{and} \quad k_i=-k_j \quad &\textrm{(by conjugate coupling)}.
    \end{align}    
\end{subequations}
For a given input mode and tidal harmonic, all bulk and interface forcing terms carry the same product phase. These selection criteria hence apply to the complete forcing and identify potentially nonzero entries of $D_{ij}$ and $C_{ij}$.

The frequencies satisfy a less strict selection criterion.  I define the resonance detuning,
\begin{equation}
    \label{eq:detuning-def}
    \detune \equiv 
    \begin{cases}
        2s\freq+\eignoj{\freq}_i - \eig{\freq} &\textrm{(direct coupling)},\\
        2s\freq+\eignoj{\freq}_i + \eig{\freq} &\textrm{(conjugate coupling)}.
    \end{cases}    
\end{equation}
The two harmonic signs $s=\pm1$ and the two coupling types (direct and conjugate) give four cases. Once both modes in a potentially resonant ordered pair $(i,j)$ are specified, the spatial conditions select a single case; for nonzero axial wavenumbers, the axial condition fixes the coupling type and the azimuthal condition fixes $s$. The pair is exactly resonant if $\detune=0$ for that same $s$. I also consider small detunings $\detune=O(\psi)$, for which the relative phase evolves on the slow timescale $\tau=\psi t$. The instability bandwidth depends on the coupling coefficients, as demonstrated below.

Figure~\ref{fig:selection-criteria} shows how the conjugate-coupling selection criteria lead to mode-pair interactions. Branches are traced by root finding combined with numerical continuation of the dispersion relation.  The densely spaced BMO branches are followed at fixed radial order, with their identification checked by kinetic-energy localisation. Black curves show the primary root branches, with $m_i=-1,0,1$ by column. Grey curves show the set of branch traces with $m_j$ and $k_j$ that satisfy \eqref{eq:mode-selection-conjugate}. They are plotted such that their intersections also satisfy the frequency criterion \eqref{eq:detuning-def} for conjugate coupling with $\detune=0$ (see caption for further details).  For the core and BMO branches, only the gravest 6 modes are shown, but there are many higher-order modes. 

Here's an example of an eigenmode pair that satisfies the mode-selection criteria and hence resonates with the tidal mode.  The core-mode crossing in Fig.~\ref{fig:selection-criteria}(a) at $\cR=1.05$ has $s=-1$, $m_1=m_2=-1$, $k_1=-k_2\simeq5.063$ and $\eigfreq_1=\eigfreq_2=\rot=0.08$. The azimuthal and axial conditions are $m_1+m_2=2s=-2$ and $k_1+k_2=0$. Since $\freq=\rot$ in this case, the frequency sum is $2\freq$, giving $\detune=0$.

\subsubsection{Resonant growth of eigenmode pairs with detuning}
\label{sec:resonant-growth}

From this point onward, I restrict attention to isolated resonant pairs, neglecting coupling to other modes on the amplitude-evolution timescale. Members of the pair have $j=1,2$ and could satisfy either the direct criteria \eqref{eq:mode-selection-direct} or the conjugate criteria \eqref{eq:mode-selection-conjugate}, but not both. However, self-resonance (excluding $k=0$) is disallowed by the criteria and hence $D_{jj}=C_{jj}=0$. I derive a growth rate for the conjugate case; the direct case follows the same procedure, and its result is given below.

Before applying \eqref{eq:amplitude-equation}, I factor the mode-coupling matrix to separate the detuning factor of eq.~\eqref{eq:detuning-def} yielding $C_{12} \equiv \widehat{C}_{12}\e^{\ii\detune\,t}$ and $\cnj{C}_{21} \equiv \cnj{\widehat{C}}_{21} \e^{-\ii\detune\,t}$. Then \eqref{eq:amplitude-equation} and its complex conjugate give 
\begin{equation}
    \dot{a}_1 = -\widehat{C}_{12} \e^{\ii\detune\,t} \cnj{a}_2, \quad
    \cnj{\dot{a}}_2 = -\cnj{\widehat{C}}_{21} \e^{-\ii\detune\,t} {a}_1, \quad\Rightarrow\quad 
    \ddot{a}_1 - \frac{\ii\detune}{\psi}\dot{a}_1 - \widehat{C}_{12}\cnj{\widehat{C}}_{21}{a}_1=0,
\end{equation}
where a dot represents a derivative with respect to $\tau=\psi t$. The third equation is obtained by differentiating the first and substituting the second. Its solution is $a_1 \propto \e^{g\tau}$ with 
\begin{equation}
    g = \frac{\ii\detune}{2\psi} \pm \sqrt{\widehat{C}_{12}\cnj{\widehat{C}}_{21} - \frac{\detune^2}{4\psi^2}}.
\end{equation}
The first term affects only the phase; the growth rate $\gamma_\detune$ in time $t$ is obtained from the real part of the positive branch.  For both conjugate and direct mode coupling,
\begin{equation}
    \label{eq:inviscid-growth-rate}
    \gamma_\detune = \psi\Re \begin{cases}
        \sqrt{ D_{12}D_{21} - \detune^2/(4\psi^2)} & \textrm{direct,}\\[1mm]
        \sqrt{ C_{12}\cnj{C}_{21} - \detune^2/(4\psi^2)} & \textrm{conjugate},
    \end{cases}
\end{equation}
where I have dropped hats from the mode-coupling matrices because their detuning factors cancel in the product. I denote the growth rate at exact resonance by $\gamma$, obtained by setting $\detune=0$ in \eqref{eq:inviscid-growth-rate}.

Figure~\ref{fig:selection-criteria} shows exactly resonant pairs of eigenmodes as points at branch intersections. Point colour encodes growth rate (with squares indicating oscillatory mode pairs).  Growth rates are computed with \eqref{eq:inviscid-growth-rate} using numerical quadrature for $C_{ij}$; they are normalised by the maximum rate $\gamma_{\rf,\dyn} = (9/16) \ellipticity |\rot|$ for the $(|m|=1,\,k\to\infty)$ subharmonic instability of an elliptical vortex in a deformed cylindrical container \citep{kerswell2002elliptical}. I compute $\gamma_{\rf,\dyn}$ using the tidal ellipticity $\ellipticity$ of equation~\eqref{eq:tidal-ellipticity}, which accounts for the dynamic tide and its resonance. Hence this normalisation compares growth rates at the same dynamic interface ellipticity while retaining differences in the tidal flow and how it couples to the eigenmodes.

The configuration of the reference growth rate corresponds to the core-mode pairs at $m_i = m_j = -1$, $s=-1$, and $\eigfreq_i= \eigfreq_j= \rot$, which are along the dotted line marking subharmonic resonance in panels~(a,d) of Fig.~\ref{fig:selection-criteria}. I plot several low-$k$ branch crossings; at $k\approx5.1$, the growth rate is $\gamma/ \gamma_{\rf,\dyn}\approx 0.993$. For subharmonic core-mode pairs at increasing $k$ (up to $k\simeq10^3$, not shown), the normalised growth rate approaches unity with $k^{-2}$. This convergence verifies recovery of the classical, short-wavelength, core-mode limit.

Two observations of Fig.~\ref{fig:selection-criteria} should be highlighted.  The first is the large growth rate ($\gamma/\gamma_{\rf,\dyn} \approx 121$) of the interfacial mode's subharmonic resonance in panel~d.  The interfacial root branch responsible for this resonance descends in frequency with decreasing BMO thickness $\cR-1$.  When $\cR < \cR_\subharm$, the branch crosses $\eigfreq = |\rot|$; because of its $m_j=s=-1$ combination, its selected conjugate mode also crosses the subharmonic line at exactly the required value of $k$ for subharmonic resonance. (The $m_j=s=+1$, not shown in Fig.~\ref{fig:selection-criteria}, achieves the same crossing at $\eigfreq=-\rot$.)  This rapidly growing, subharmonic, interfacial-mode resonance is the most important discovery obtained by the present analysis.

The second observation of Fig.~\ref{fig:selection-criteria} is that subharmonic BMO-mode pairs grow faster than core-mode pairs. At $\cR=1.05$ (panel~(a)), the BMO pairs grow at $\gamma/\gamma_{\rf,\dyn}\approx6$. At $\cR=1.005$ (panel~(g)), the corresponding crossings move to larger $|k|$, as expected from the scaling in \S\ref{sec:eigenmodes}, and the fastest BMO pairs reach $\gamma/\gamma_{\rf,\dyn}\approx66$. The thin-BMO limit explains this enhancement relative to the reference rate. For a subharmonic BMO-mode pair of fixed radial order, $\gamma\sim(3/16) \ellipticity|\rot|/(\cR-1)$, giving $\gamma/\gamma_{\rf,\dyn}\sim[3(\cR-1)]^{-1}$ when both rates use the dynamic ellipticity. This result follows from the leading-order projection~\eqref{eq:projection-operator}, neglecting the eigenmode displacement $\eig{\eta}$ but retaining the tidal displacement $\tide{\eta}$ in the interface coupling.

The coupling products $C_{12}\cnj{C}_{21}$ and $D_{12}{D}_{21}$ in \eqref{eq:inviscid-growth-rate} are real for the inviscid model considered here. For a pair with a positive coupling product, the growth rate at exact resonance, $\gamma$, also sets the tolerance to detuning. Holding the coupling coefficients at their resonant values, \eqref{eq:inviscid-growth-rate} gives a semicircular profile, $\gamma_\detune=(\gamma^2-\detune^2/4)^{1/2}$, with growth confined to $|\detune|<2\gamma$. For the subharmonic pairs considered here, $\detune=2(\rot-\freq)$, so the half-width in $\freq$ is $\gamma$.  Core-mode pairs approach the classical cylindrical half-width $\gamma_{\rf,\dyn}$ in the large-$k$ limit, while the BMO-mode pairs have bands about $6$ and $66$ times as wide at $\cR=1.05$ and $1.005$, respectively. The interfacial pair at $\cR=1.005$ has a band about $121$ times as wide. Nevertheless, the fractional half-width $\gamma/|\rot|$ scales linearly with $\psi$ and remains small for sufficiently weak tides. For the interfacial-mode pair $\gamma/|\rot|\simeq687\psi$, so a $\pm1\%$ tolerance about the resonant frequency in a frozen-coupling estimate gives $\psi\simeq1.45\times10^{-5}$. This is the marginal forcing magnitude for inviscid instability when the tidal frequency differs from its resonant value by $1\%$.

\subsection{Viscous damping}
\label{sec:viscous-damping}

The theory thus far has considered inviscid flow, which has simplified the analysis.  However, viscous stresses dissipate the kinetic energy of positive-energy eigenmodes and hence damp instability. Previous analyses have accounted for this by subtracting the damping rate from $\gamma$, the inviscid growth rate. That work has considered only one-fluid domains. The present, two-fluid case requires further development.

There are three contributions to viscous damping: within the bulk fluids, in a boundary layer with the rigid outer boundary, and in a double-boundary layer at the core--BMO interface. I briefly recount the classical results for the first two.  The third arises from the viscous layers on either side of the core--BMO interface, analogous to those found in the spherical tidal-flow model of \cite{Kiernan26}.

In theories for rotating fluids, the importance of viscosity is typically measured by the Ekman number. I define $E$ as the Ekman number of the core and $E_O$ as that of the BMO,
\begin{equation}
    \label{eq:ekman-def}
    \Ek \equiv \frac{\nu_C}{|\rot_E|R_C^2}, \qquad
    \Ek_O \equiv \frac{\nu_O}{|\rot_E|(R_O-R_C)^2} = \frac{\noc\Ek}{(\cR-1)^2},  
\end{equation}
where $\noc \equiv \nu_O/\nu_C$ is the ratio of kinematic viscosities. At the cylindrical boundaries, the leading tangential balance is between unsteady acceleration and viscous diffusion normal to the boundary, giving oscillatory Stokes layers \citep{kerswell1995viscous}. For the $n=0$ subharmonic resonances considered below, the eigenmode frequency equals the spin frequency in magnitude, so the Ekman numbers provide a convenient measure of the layer thicknesses,
\begin{equation}
    \label{eq:stokes-layer-thicknesses}
    \delta_C \equiv \left(\frac{2\,\Ek\,|\rot|}{|\eig{\freq}|}\right)^{1/2}, \qquad
    \delta_O \equiv \left(\frac{2\noc\,\Ek\,|\rot|}{|\eig{\freq}|}\right)^{1/2} = \sqrt{\noc}\,\delta_C
\end{equation}
in the core and BMO, respectively.  The boundary layer analysis requires that $\delta_O \ll \cR-1$ and hence, for subharmonic resonance, that $\Ek_O\ll1$. 

The aim here is to estimate the total viscous dissipation associated with one unforced, nominally inviscid eigenmode. The local, dimensionless rate of viscous dissipation for mode~$j$ is
\begin{gather}
    \label{eq:dynamic-viscosity-strain-rate}
    \dissrate_j \equiv 2\Ek|\rot|\mu\cnj{\eig{\vec{\strr}}}:\eig{\vec{\strr}}, \\
    \textrm{with} \quad \mu \equiv \begin{cases}
        1 & r\le1,\\
        \roc\noc & 1<r\le\cR,
    \end{cases} \qquad
    \eig{\vec{\strr}} \equiv \tfrac{1}{2}\left[ \Grad\eig{\vec{\vel}} + (\Grad\eig{\vec{\vel}})^\transpose \right].
\end{gather}
If dissipation leads to a decay of mode amplitude with $\exp(-\lambda_j t)$ and hence mode energy with $\exp(-2\lambda_j t)$, then the amplitude-decay rate equals the volume-integrated dissipation rate divided by twice the mode energy.

I build up the total decay rate $\lambda_j$ in terms of the sum of the three parts, $\lambda_j = \lambda_j^\bulk + \lambda_j^\wall + \lambda_j^\iface$, where these are due to viscous dissipation in the bulk, near-$\cR$ boundary layer, and near-interface boundary layers.

\subsubsection{Bulk and BMO--mantle boundary damping}
\label{sec:bulk-and-BMO-damping}

Bulk damping is assessed by integrating the viscous work rate over the full domain,
\begin{equation}
    \label{eq:lambda-bulk}
    \lambda_j^\bulk = \frac{2\pi}{N_j}\int_0^\cR r \dissrate_j \, \infd r.
\end{equation}
The integral is evaluated piecewise, using the strain of the inviscid eigenmode within each fluid. The tangential velocity jump at the interface is accounted for separately in the boundary-layer dissipation.

At the rigid outer boundary, viscosity brings a no-slip condition and I obtain the leading damping contribution by integrating the viscous dissipation through a local Stokes layer, following \S5.13 of \cite{batchelor2000fluid}. Adapting Batchelor’s boundary-layer dissipation result~(5.13.10) to the cylindrical sidewall gives
\begin{equation}
    \label{eq:lambda-wall}
    \lambda_j^\wall = \frac{2\pi\cR}{N_j}\frac{\roc\noc|\rot|\Ek} {\delta_O}\left.\left(\cnj{\eig{\vec{T}}}\cdot\eig{\vec{T}}\right)\right\vert_{\cR}, 
    \quad\textrm{where}\quad 
    \eig{\vec{T}}(r) \equiv \eig{V}(r)\phat + \eig{W}(r)\zhat
\end{equation}
is the complex amplitude of the inviscid tangential velocity (referred to below as the velocity).  This result holds asymptotically when $\delta_O\sqrt{k_j^2 + (m_j/\cR)^2} \ll 1$, i.e., the Stokes-layer thickness is small relative to variations along the boundary.

\begin{figure}
    \centering
    \includegraphics[width=\linewidth]{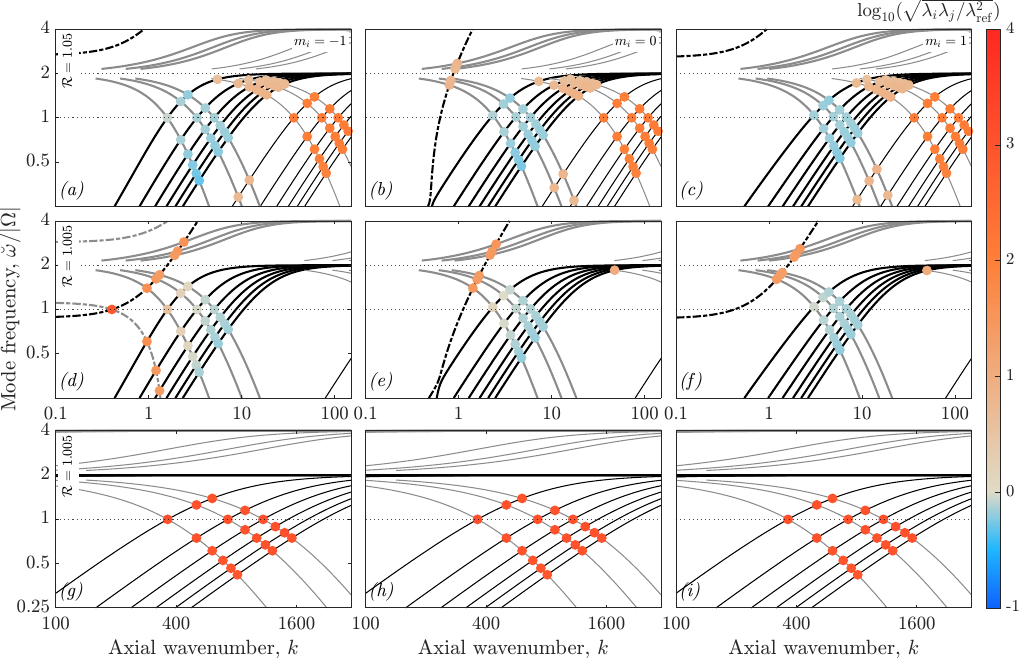}
    \caption{Total viscous damping of the mode pairs in Fig.~\ref{fig:selection-criteria}. Circles mark all branch crossings, including those with zero inviscid growth, and are coloured by $\log_{10}\! \sqrt{\lambda_i\lambda_j/\lambda_\rf^2}$. The total damping rate of mode $j$ is $\lambda_j=\lambda_j^\bulk +\lambda_j^\wall +\lambda_j^\iface$. The reference rate is $\lambda_\rf\equiv |\rot|\sqrt{9\Ek/32}$, the sidewall damping rate of a short-wavelength subharmonic mode in an infinitely long, rigid cylinder of unit radius \citep[eq.~(A14)]{eloy2003elliptic}. All panels use $\Ek=10^{-15}$ and $\noc=20$.}
    \label{fig:damping-rate}
\end{figure}

\subsubsection{Core--BMO boundary}
\label{sec:core-BMO-damping}

With viscosity, tangential velocity and traction are continuous at the moving core--BMO interface.  These conditions constrain the dissipation in the double-boundary layer that straddles the interface.  Denote the unknown interface velocity in this viscous layer as $\eig{\vec{T}}^\iface$. This is distinct from the tangential velocities defined as one-sided inviscid limits at the interface,
\begin{equation}
    \label{eq:tangential-velocity-interface}
    \eig{\vec{T}}^C = \lim_{r\to1^-}\eig{\vec{T}}(r),\qquad 
    \eig{\vec{T}}^O = \lim_{r\to1^+}\eig{\vec{T}}(r).
\end{equation}
I evaluate interface conditions at $r=1$ because the eigenmodes are already first-order perturbations of size $\epsilon$.  The tangential stresses are approximated by the velocity change across the boundary layer, multiplied by the respective dynamic viscosity and divided by the layer thickness. The same complex Stokes factor multiplies the traction on both sides of the interface. This factor cancels in the continuity condition,
\begin{equation}
    \label{eq:traction-continuity-interface}
    \frac{\eig{\vec{T}}^\iface - \eig{\vec{T}}^C}{\delta_C}
    = \roc\noc\,\frac{\eig{\vec{T}}^O - \eig{\vec{T}}^\iface}{\delta_O}
    \qquad\Rightarrow\qquad
    \eig{\vec{T}}^\iface = \frac{\eig{\vec{T}}^C + \roc\sqrt{\noc}\,\eig{\vec{T}}^O}{1 + \roc\sqrt{\noc}}.
\end{equation}
With this tangential interface velocity, I apply Batchelor's result~(5.13.10) to form the integrated dissipation rate on each side of the interface.  Summing these and using $\delta_O = \sqrt{\noc}\delta_C$ gives
\begin{equation}
    \label{eq:lambda-interface}
    \lambda_j^\iface = \frac{2\pi}{N_j}\frac{\Ek|\rot|}{\delta_C}\frac{\roc\sqrt{\noc}}{1+\roc\sqrt{\noc}}\left|\eig{\vec{T}}^O-\eig{\vec{T}}^C\right|^2.
\end{equation}
This result can be understood by introducing the viscous impedance $Z$, which is the dynamic viscosity divided by the boundary layer thickness.  The ratio of BMO to core impedance is then 
\begin{equation}
    \impratio \equiv Z_O/Z_C = \roc\sqrt{\noc}.
\end{equation}
For $\impratio \gg 1$, the interface velocity approaches $\eig{\vec{T}}^O$ and near-interface dissipation is concentrated on the core side (a rigid wall corresponds to $\impratio\to\infty$). Equipartition of dissipation is predicted for equal impedances; this is achieved for $\roc = 1/2$ when $\noc = 4$. \cite{Kiernan26} estimated $\roc=1/2$ and $\noc=20$, putting $\sqrt{5}\times$ more dissipation into the boundary layer on the core side of the interface than into the BMO side.

Figure~\ref{fig:damping-rate} plots relative damping rate for $i,j$ mode pairs, assuming the kinematic viscosity ratio $\noc=20$.  Point colours show the base-10 logarithm of the geometric mean of the individual damping rates $\lambda_i$ and $\lambda_j$, each normalised by a reference damping rate $\lambda_\rf$ (analogous to $\gamma_{\rf,\dyn}$ of Fig.~\ref{fig:selection-criteria}). The reference mode inhabits an infinite, unit-radius cylinder with rigid walls and otherwise identical physical parameters. The short-wavelength subharmonic mode in this reference system has a Stokes-layer damping rate given by \cite{eloy2003elliptic} as $\lambda_\rf \equiv |\rot|\sqrt{9{\Ek}/{32}}$.

The dissipation rates plotted in Figure~\ref{fig:damping-rate} indicate that mode pairs which include BMO flow are more dissipative than those where flow is essentially confined to the core.  The interface mode drives a large-scale flow in the BMO, leading to boundary-layer dissipation at the wall and interface. This effect is strongest at the subharmonic resonance where both members of the mode pair are interface modes; it carries over to cases where the interface mode resonates with a core mode.  In contrast, core--core modes have damping that is of order $\lambda_\rf$ and usually below it.  Then, moving to larger $k$ (particularly in panels (g--i)), the BMO--BMO modes show rapid dissipation, again dominated by the Stokes boundary layers. Dissipation of cross-coupled core--BMO modes has a rate that is intermediate.  
Bulk dissipation contributes less than $2\%$ of the total viscous damping of every mode shown in Fig.~\ref{fig:damping-rate}. Its contribution can become large for high-$k$, core-localised mode-pairs that are not shown here.  I discuss the relative contributions of $\lambda_j^\bulk$, $\lambda_j^\wall$ and $\lambda_j^\iface$ further below, in the context of subharmonic instability.

\subsection{Net growth rates at subharmonic resonance}
\label{sec:subharmonic}

 Previous authors have focused on subharmonic pairs (with $\eigfreq_1=\eigfreq_2=|\rot|$) as canonical for parametric instability \citep{eloy2003elliptic}. Subharmonic pairs achieve the largest inviscid growth rates in Figure~\ref{fig:selection-criteria} for their particular set of azimuthal wavenumbers.   In this section I assume $\orbit=0$ and $\rot>0$ and focus on the conjugate-coupled pair with $m_1=m_2=-1$ and $s=-1$, satisfying \eqref{eq:mode-selection-conjugate} and with detuning $\detune=0$. Branch crossings for this combination appear along the subharmonic line in the first column of panels of Figs.~\ref{fig:selection-criteria}~and~\ref{fig:damping-rate}.

\begin{figure}
    \centering
    \includegraphics[width=\linewidth]{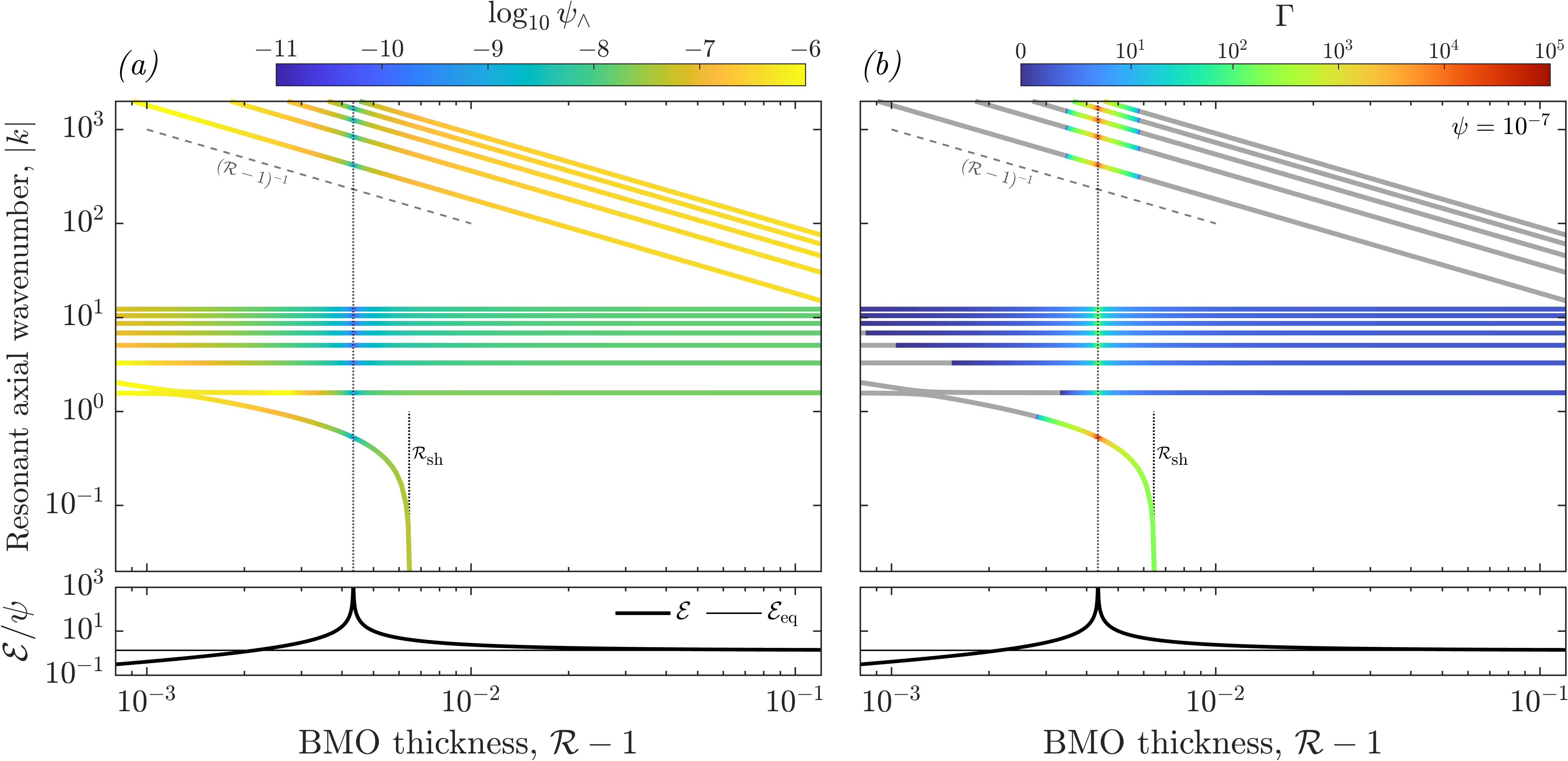}
    \caption{Subharmonic resonance of conjugate-coupled pairs with $m_1=m_2=-1$ and $k_1=-k_2$, for $\orbit=0$, $\Ek=10^{-15}$ and $\noc=20$. The curves show the resonant axial wavenumber $|k|$ versus BMO thickness $\cR-1$ for the interfacial branch, the first 7 core branches, and the first 5 BMO branches. \textit{(a)} Colour shows $\log_{10}\psicrit$, where $\psicrit$ is the tidal forcing magnitude at which inviscid growth balances viscous damping. \textit{(b)} Colour shows the normalised net growth rate $\Gamma \equiv \gamma_\net/\gamma_{\rf,\eq}$ at $\psi=10^{-7}$, where the normalising factor is the short-wavelength cylindrical reference rate,  $\gamma_{\rf,\eq} \equiv(9/16) \ellipticity_\eq|\rot|$ \citep{kerswell2002elliptical}. Grey segments denote negative net growth rate. This reference rate uses the equilibrium ellipticity (the growth calculation for $\gamma_\net$ retains the dynamic tide). Dotted vertical lines mark the tidal resonance and the long-wavelength interfacial subharmonic threshold $\cR_\subharm$ \eqref{eq:critical-bmo-thickness}. The dashed guide shows $|k|\propto(\cR-1)^{-1}$. The strips below both panels show the dynamic (thick) and equilibrium (thin) tidal ellipticities divided by $\psi$.}
    \label{fig:subharmonic-growth}
\end{figure}

The two modes in each selected pair are related by axial reflection, with $k_1=-k_2$, and hence have identical amplitude decay rates, $\lambda_1 = \lambda_2 \equiv \lambda$. In addition to damping the modes, viscosity shifts the eigenmode frequencies \citep{eloy2003elliptic}. However in an infinite cylinder, this small frequency shift can generally be offset by adjusting the axial wavenumber $k$ to restore exact resonance. I neglect this shift and evaluate growth and damping at the inviscid resonant wavenumbers. Damping adds the same diagonal term $-\lambda/\psi$ to both amplitude equations in slow time $\tau$. This shifts both growth exponents by $-\lambda$ in time $t$, so the solution that grows in the inviscid limit has
\begin{equation}
    \label{eq:net-growth-rate}
    a_j \propto \e^{\gamma_\net t},
    \qquad \gamma_\net(\psi) \equiv \gamma(\psi) - \lambda.
\end{equation}
I seek to determine when $\gamma_\net > 0$ for a subharmonic mode pair and which pair maximises $\gamma_\net$ as the model parameters vary. The full set of parameters that affect $\gamma_\net$ for a resonant mode-pair with a particular $k$ is $\cR,\, \roc,\, \noc,\, \Ek,\, \rot,\, \orbit$ and the forcing magnitude $\psi$. A detailed exploration of the full parameter space is beyond the current scope; I focus here on the effect of BMO thickness and the character of the mode pair.

The inviscid growth rate $\gamma$ depends linearly on $\psi$, whereas the damping rate $\lambda$ is independent of $\psi$.  For a given mode pair, neutral stability is associated with a particular forcing magnitude $\psicrit$, which is obtained by solving $\gamma(\psicrit) - \lambda = 0$. In Figure~\ref{fig:subharmonic-growth}(a), I display $\log_{10}\psicrit$ as a function of $\cR-1$ and $k$ for various subharmonic mode pairs.  Smaller values of $\psicrit$ indicate a greater propensity for instability, but $\psicrit$ does not determine the net growth rate of the instability. A measure of the net growth rate at $\psi=10^{-7}$ is shown in Figure~\ref{fig:subharmonic-growth}(b). Using the same axes as in panel~(a), I plot $\Gamma \equiv \gamma_\net/\gamma_{\rf,\eq}$, which is normalised by $\gamma_{\rf,\eq} \equiv (9/16)\ellipticity_\eq|\rot|$.  The lower panels show both equilibrium and dynamic ellipticities. The equilibrium ellipticity is independent of $\cR$, whereas the dynamic ellipticity increases sharply towards tidal resonance. Figure~\ref{fig:selection-criteria} factors out this amplification by normalising at the dynamic ellipticity. Here, using the equilibrium ellipticity for the reference rate leaves the amplification visible in $\Gamma$. 

Figure~\ref{fig:subharmonic-growth} shows three mode-pair types that appear along the subharmonic line in Fig.~\ref{fig:selection-criteria}.  At largest values of $k$ are five BMO-mode pairs. They are recognisable by their scaling $k \propto(\cR-1)^{-1}$, which arises from the approximate quantisation of these modes within the radial span of the BMO.  Below these are seven core-mode pairs, which are almost entirely confined to radii less than unity.  They are recognisable by having $k$ values independent of $\cR$. Finally, at lowest $k$, is the interfacial-mode pair.  The pair's interfacial-mode branch intersects the subharmonic line for $\cR < \cR_\subharm(\roc,\rot,\orbit)$, which is given in eq.~\eqref{eq:critical-bmo-thickness}. As evident from the flow pattern in Fig.~\ref{fig:eigenmode-slices}(a), this mode involves interface displacement and flow throughout the domain.  As the BMO thins through the avoided crossing at $\cR-1 \simeq 10^{-3}$, the interfacial character passes from the lowest-$|k|$ branch to the next higher-$|k|$ branch.

To explain the numerical results in Fig.~\ref{fig:subharmonic-growth}, I obtain limiting expressions for the net growth rates of the three mode families. For core pairs I take the short-wavelength limit with negligible BMO flow. For BMO pairs I take the thin-layer limit at fixed radial order. For the interfacial pair I assume the BMO is shallow relative to the tangential wavelength. Away from core-mode resonances, the inviscid core flow is then negligible at leading order. In all three cases the tide is weak and thin Stokes layers dominate viscous damping. The derivations are given in Appendix~\ref{sec:asymptotics} and yield
\begin{equation}
    \label{eq:net-growth-asymptotics}
    \gamma_\net \simeq \frac{9}{16}|\rot|\ellipticity
    \begin{cases} 
        \left[1-\dfrac{2\delta_C}{3\ellipticity}
        \dfrac{\roc\sqrt{\noc}}{1+\roc\sqrt{\noc}}\right],
        & \text{core pairs}, \\[3ex]
        \dfrac{1}{3(\cR-1)}
        \left[1-\dfrac{2\delta_O}{\ellipticity}
        \dfrac{2+\roc\sqrt{\noc}}{1+\roc\sqrt{\noc}}\right],
        & \text{BMO pairs}, \\[3ex]
        \dfrac{2}{9(\cR-1)}
        \left[\dfrac{3+k^2}{1+k^2}-\dfrac{2\delta_O}{\ellipticity}
        \dfrac{2+\roc\sqrt{\noc}}{1+\roc\sqrt{\noc}}\right],
        & \text{interfacial pair}.
    \end{cases}
\end{equation}
The common prefactor is the classical inviscid growth rate at the dynamic ellipticity, $\gamma_{\rf,\dyn}$. The two terms in each bracket of \eqref{eq:net-growth-asymptotics} represent inviscid growth and viscous damping, and their balance gives the marginal dynamic ellipticity. At subharmonic resonance with $\orbit=0$, $|\eig{\freq}|=|\rot|$, so the boundary-layer thicknesses \eqref{eq:stokes-layer-thicknesses} reduce to $\delta_C =\sqrt{2\Ek}$ and $\delta_O =\sqrt{2\noc\Ek}$.

The elliptical instability number $\Ei\equiv\ellipticity/\sqrt{\Ek}$ measures the competition between inviscid growth and viscous boundary-layer damping \citep[eq.~(6.5)]{Kiernan26}. For each resonant pair, their ratio is $\gamma/\lambda \simeq \Ei/\Ei_{\mathrm{crit}}$, with $\Ei_{\mathrm{crit}}$ obtained by setting $\gamma_\net=0$ in \eqref{eq:net-growth-asymptotics}. Formulae and values for  $\Ei_{\mathrm{crit}}$ for each subharmonic mode-pair family are given in Table~\ref{tab:ei-thresholds}. For the parameters considered here, core pairs require the least ellipticity because they are most weakly damped. The interfacial-pair ellipticity threshold is lower than the BMO-pair threshold, particularly at small $k$. Near tidal resonance, a given forcing $\psi$ produces a larger ellipticity, so the marginal forcing $\psicrit$ plotted in Fig.~\ref{fig:subharmonic-growth}(a) decreases for all three families.

\begin{table}
    \centering
    \begin{tabular}{@{}lcc@{}}
        \toprule
        Subharmonic pair & $\Ei_{\mathrm{crit}}$ & At $\roc=0.5$, $\noc=20$ \\
        \hline
        Core & $\dfrac{2\sqrt{2}}{3}\dfrac{\impratio}{1+\impratio}$ & $0.65$ \\[2ex]
        BMO & $2\sqrt{2\noc}\dfrac{2+\impratio}{1+\impratio}$ & $16.6$ \\[2ex]
        Interfacial & $2\sqrt{2\noc}\dfrac{2+\impratio}{1+\impratio}
            \dfrac{1+k^2}{3+k^2}$ & $6.50$ at $k=0.54$ \\[2ex]
        \bottomrule
    \end{tabular}
    \caption{Asymptotic thresholds from \eqref{eq:net-growth-asymptotics}, expressed in terms of the elliptical instability number $\Ei$ of \citet[eq.~(6.5)]{Kiernan26}. The thresholds apply at exact subharmonic resonance with $\orbit=0$ and Stokes-layer damping. Here $\impratio=\roc\sqrt{\noc}$ is the BMO-to-core impedance ratio.}
    \label{tab:ei-thresholds}
\end{table}

The asymptotic rates in \eqref{eq:net-growth-asymptotics} explain the contrast between the three mode families in Fig.~\ref{fig:subharmonic-growth}(b) at $\psi=10^{-7}$. Away from tidal resonance, core pairs grow at close to the classical rate ($\Gamma\simeq1$) over much of the thickness range. Near tidal resonance, the amplified tide increases inviscid growth for all three families. The BMO pairs grow only in this region, where tidal amplification is sufficient to overcome their damping. For both BMO and interfacial pairs, the inverse-thickness factor does not change the sign of the net rate, but it magnifies positive rates where growth exceeds damping. At $\cR-1=0.005$, for example, the net growth rates of the fastest BMO pair and the interfacial pair are about $30\times$ and $100\times$ that of the fastest core pair, respectively. Predicting a finite peak growth rate at tidal resonance itself requires a mechanism that limits the tidal amplitude, such as viscous damping of the tide.

\begin{figure}
    \centering
    \includegraphics[width=0.6\linewidth]{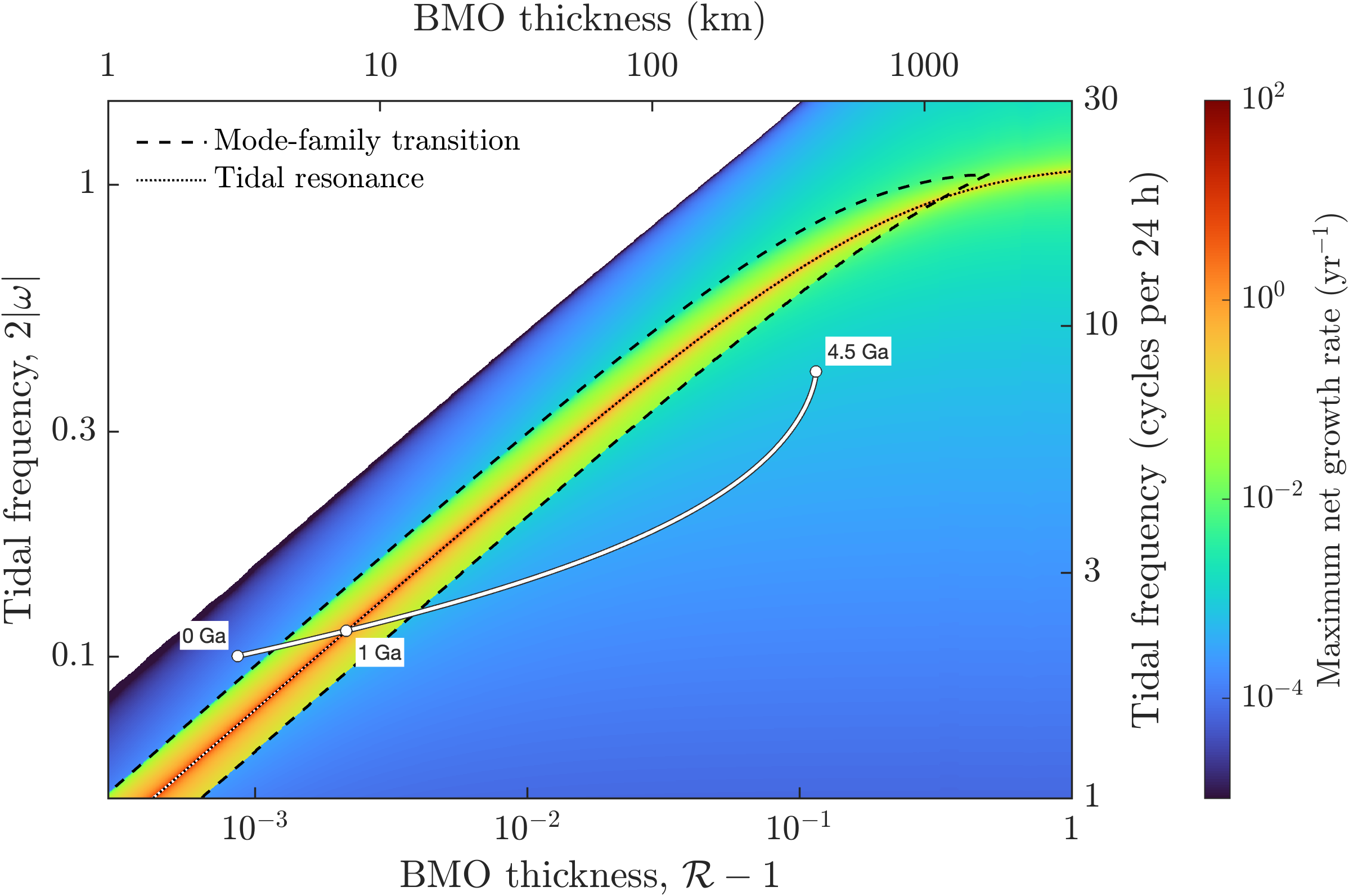}
    \caption{Maximum positive net growth rate $\gamma_\net$ among the three gravest core pairs, the two gravest BMO pairs and the interfacial pair at subharmonic resonance. The calculation uses $m_1=m_2=-1$, $\orbit=0$, $\psi=10^{-7}$, $\Ek=10^{-15}$, $\roc=0.5$ and $\noc=20$. The dimensional axes use a core radius $R_C=3480\,\mathrm{km}$ and a time scale $(\pi G\rho_C)^{-1/2}$ with $\rho_C=10^4\,\mathrm{kg\,m^{-3}}$. The dashed line separates regions where core and interfacial pairs grow fastest. The dotted line marks tidal resonance; the white strip excludes points where the tidal displacement reaches or exceeds $1\%$ of the BMO thickness. The white curve traces the illustrative Earth--Moon history of figure~\ref{fig:history}, with ages marked at 0, 1 and 4.5~Ga.}
    \label{fig:growth-rate-map}
\end{figure}

To assess the effect of tidal frequency on net growth, I vary $2|\freq|$ as well as $\cR-1$ in Figure~\ref{fig:growth-rate-map}. The values of $\psi$ and $\Ek$ are the same as in Fig.~\ref{fig:subharmonic-growth}, where $2|\freq|=0.16$. Since $\freq=\rot$ for $\orbit=0$, I vary the spin rate and recalculate the subharmonic axial wavenumbers at each point. Colour shows the largest positive $\gamma_\net$ among the three gravest core pairs, the two gravest BMO pairs and the interfacial pair where it exists. The dashed line separates regions where core and interfacial pairs set this maximum. Well below tidal resonance, where the tide approaches its equilibrium form, core pairs grow fastest. For a thin BMO, the interfacial pair grows fastest near tidal resonance, but at sufficiently high frequencies none of the pairs grows. BMO pairs can outgrow core pairs near tidal resonance, but wherever they do so, the interfacial pair grows faster still. For $\cR-1\gtrsim0.33$, the interfacial pair first attains subharmonic resonance above the tidal-resonance frequency, so core pairs grow fastest close to tidal resonance. Core pairs have $|k|$ between about $1.8$ and $7$ where they lead growth, whereas the interfacial pair has $|k|<0.9$ and hence a longer axial wavelength.

\section{Discussion}
\label{sec:discussion}

This manuscript presents a theory for tidally driven elliptical instability in an infinite cylinder containing a liquid-iron core and a lighter, immiscible basal magma ocean. In addition to the classical Kelvin modes of the core, the two-layer system admits inertial modes largely confined to the BMO and interfacial gravity modes that drive flow in both fluids. The forced tide can itself resonate.

To compare inviscid growth with classical results on an equal basis, I normalise by the classical rate at the same dynamic ellipticity. Among the pairs examined, the largest rates occur for subharmonic self-pairs rather than for pairs drawn from different branches. At large $|k|$, core pairs approach the classical rate. For BMO pairs the enhancement is asymptotic to $1/[3(\cR-1)]$ in the thin-layer limit at fixed radial order. Interfacial self-pairs can attain subharmonic resonance when the BMO is sufficiently thin and can outgrow even BMO pairs. Their normalised growth rates generally increase as the BMO thins, even where further thinning weakens the tide.

For the modes examined, viscous damping is dominated by Stokes layers at the outer wall and on either side of the core--BMO interface. BMO and interfacial modes exhibit appreciable tangential slip at both boundaries and generally damp more rapidly than core modes. For core modes with weak inviscid BMO flow, however, the interface can move tangentially with the core, reducing the velocity change across the core-side Stokes layer relative to a rigid wall. The core-mode asymptote~\eqref{eq:net-growth-asymptotics} gives a damping rate of $\lambda_\rf\impratio/(1+\impratio)$.

To quantify this shielding, I compare subharmonic core pairs with single-fluid Kelvin modes of the same radial order, evaluating each at its own subharmonic axial wavenumber \citep[eq.~(A3)]{eloy2003elliptic}. At $\cR=1.05$, the BMO reduces total damping by $23$--$31\%$ across the gravest seven radial orders and roughly halves dissipation in the core boundary layer at equal core kinetic energy. At $\cR=1.005$, higher radial orders show similar reductions, but the lowest-order pair damps nearly three times as fast as its single-fluid counterpart. This is because opposing tangential flows increase interfacial dissipation, and the outer wall adds further damping. Where shielding occurs, it can lower the threshold for instability but makes little difference to net growth once inviscid growth greatly exceeds damping.

Tidal resonance lowers the threshold by a different mechanism. A given forcing $\psi$ produces a larger ellipticity, so less forcing is needed for growth to balance damping. Note that it is the forced tide that approaches resonance; the eigenmode pairs are already at exact subharmonic resonance ($\detune=0$). Once growth exceeds damping, the inverse-thickness factor in \eqref{eq:net-growth-asymptotics} magnifies the positive net rates of BMO and interfacial pairs, which can then far exceed those of core pairs.

\begin{figure}
    \centering
    \includegraphics[width=0.9\linewidth]{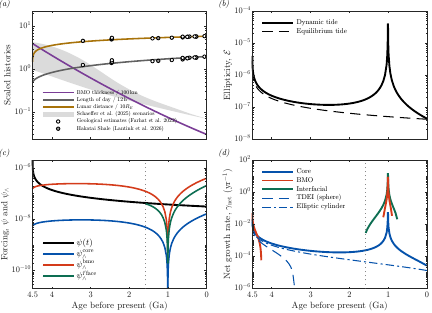}
    \caption{Illustrative Earth history and subharmonic tidal instability for $\orbit=0$, $\nu_C=10^{-6}\,\mathrm{m^2\,s^{-1}}$ and $\noc=20$. \textit{(a)} Prescribed histories of BMO thickness, length of day and lunar distance, adapted from \citet[figure~11]{Kiernan26}. The trajectory in BMO thickness and tidal frequency is shown by the white curve in figure~\ref{fig:growth-rate-map}. The grey band spans BMO thicknesses recomputed for the $10$ and $20$~TW scenarios of \citet[figure~3A]{schaeffer2025energetically}. White circles show proxy-based estimates of day length and lunar distance from \citet[tables~D.1 and~D.2]{farhat2022resonant}; the quoted uncertainty intervals are smaller than the symbols at this scale. Grey circles show the two estimates at 1.25~Ga inferred from a single cyclostratigraphic constraint in the Hakatai Shale \citep{lantink2026earthmoon}. \textit{(b)} Dynamic and equilibrium interface ellipticities, $\ellipticity$ and $\ellipticity_\eq$. Results based on the dynamic tide are omitted where the tidal displacement amplitude is at least $1\%$ of the BMO thickness. \textit{(c)} Tidal forcing $\psi(t)$ and the lowest marginal forcing $\psicrit(t)$ among the computed subharmonic pairs in each mode family. \textit{(d)} Net growth rate $\gamma_\net$ of the fastest-growing pair in each family, shown only where positive. Both benchmark curves subtract viscous damping from the same inviscid growth rate for an elliptic cylinder, $(9/16)\ellipticity_\eq|\rot_E|$. The dashed curve uses full-sphere spin-over damping, $2.62|\rot_E|\sqrt{\Ek}$ \citep{cebron2012}; the dash-dotted curve uses cylindrical sidewall damping, $|\rot_E|\sqrt{9\Ek/32}$ \citep[eq.~(A14)]{eloy2003elliptic}. The dotted guides in panels~(c) and (d) mark the age at which $\cR$ crosses the interfacial subharmonic threshold $\cR_\subharm$ \eqref{eq:critical-bmo-thickness}.}
    \label{fig:history}
\end{figure}

In the Earth--Moon system, lunar recession and Earth spin-down change the tidal forcing \citep{farhat2022resonant}, while secular cooling thins the BMO \citep{labrosse2007crystallizing}. Figure~\ref{fig:history}(a) combines the spin and lunar-distance histories of \citet{Kiernan26} with an illustrative BMO history chosen to cross tidal resonance at about 1~Ga. The BMO thins from 400 km at 4.5~Ga to 3~km at present, along a modified exponential.  This history, plotted in Fig.~\ref{fig:growth-rate-map}, shows where the evolving BMO thickness and tidal frequency carry the system across the tidal-resonance curve. Figure~\ref{fig:history}(b) shows the amplification of the tide as a function of time along this history. The comparison of $\psi$ and $\psicrit$ in Fig.~\ref{fig:history}(c) shows that core pairs do not need this amplification; for much of the earlier history, the forcing exceeds their lowest threshold by an order of magnitude or more. Interfacial pairs become unstable on approach to resonance, while BMO pairs grow both near resonance and briefly at the oldest ages. In Fig.~\ref{fig:history}(d), the leading core pair grows at close to the classical elliptic-cylinder rate away from resonance. At about 1.1~Ga, the leading BMO and interfacial pairs grow at about $0.1$ and $0.3~\mathrm{yr}^{-1}$, respectively, several thousand times the net elliptic-cylinder benchmark rate based on the equilibrium tide.

Rapid growth near tidal resonance provides a route for transferring mechanical energy from the Earth--Moon system to fluid motion in the core and BMO. Whether that motion could sustain or strengthen a terrestrial dynamo remains open \citep{reddy2018turbulent, landeau2022sustaining, vidal2026did}. Palaeointensity estimates from the Midcontinent Rift suggest that the field at about 1.1~Ga was comparable to or stronger than today's \citep{sprain2018field, Zhang2022}, although the highest estimates are disputed \citep{Huang2025}. Measurements from other regions and from either side of this interval are needed to establish whether the high values record a global change and how long it lasted. A tidal resonance near this time is plausible given constraints on orbital evolution and BMO histories, but its timing remains uncertain because it depends on how the density and thickness of the BMO evolved. The calculated growth rates cannot establish whether the amplified tide could account for the reported field strengths.

There is (near) universal agreement that Earth's shape does not approximate an infinite cylinder. In the cylinder, the axial wavenumber $k$ can be tuned to achieve exact subharmonic resonance. In a sphere there is no $k$ to tune, so the available pairs may be too far from resonance to grow. However, a deformable core--BMO interface introduces interfacial gravity modes and can shift core inertial-mode frequencies, changing which pairs lie close to resonance. A resonantly amplified tide \citep{Kiernan26} could also widen the instability bandwidth. Assessing these effects requires calculating both the eigenmodes and the viscous tide of the rotating spherical core--BMO system and determining how they couple. The present calculation damps the eigenmodes but not the forced tide. It cannot predict the peak growth rate at tidal resonance, where the inviscid tide is singular and the small-displacement approximation fails. Moreover, the two-mode cylindrical result~\eqref{eq:inviscid-growth-rate} assumes an isolated pair. If another mode couples nearly resonantly to either member, the growth rate must be determined from the amplitude equations for the full set.

Resolving these issues would establish which modes grow and how fast, but not whether the instability helps sustain a dynamo. That depends on how the instability saturates and how the two fluids share the tidal power. \citet{ziegler2013implications} proposed that convection in a sufficiently conducting BMO could sustain Earth's early magnetic field, potentially aided by tidally driven shear in the core. However, \citet{schaeffer2025energetically} found that convection alone may only bring the BMO close to dynamo onset. The results show that tides transfer mechanical power directly to BMO motions through elliptical instability. Tides and convection together could thus sustain a dynamo where convection alone falls short. How tides and convection exchange energy remains uncertain \citep{Terquem23}, and simulations of rotating single fluids show that convection can weaken the elliptical instability \citep{cebron2010tidal, deVries23}. Testing whether these flows sustain a field requires a coupled magnetohydrodynamic calculation that includes both sources of power and allows the magnetic field to modify the instability \citep{kerswell1994tidal, cebron2012}.

\section{Conclusions}
\label{sec:conclusions}

A basal magma ocean changes more than the amplitude of the tide. In the rotating cylinder, I recovered the tidal resonance identified by \citet{Kiernan26} and found that the amplified tide can excite BMO inertial and interfacial gravity modes as well as the classical core modes. These families have distinct tidal-ellipticity thresholds to achieve net growth. For the parameters considered here, core pairs require the least ellipticity and can grow far from tidal resonance. BMO and interfacial pairs require greater ellipticity, but their net growth rates near tidal resonance can exceed those of core pairs by a factor of $100$ or more.

Tidal resonance lowers the forcing needed to reach these thresholds by producing a larger ellipticity for the same tidal potential. Along the illustrative Earth-history trajectory, this allows BMO and interfacial pairs to overtake the core pairs near resonance. Exact tuning of a mode pair relies on the continuous axial wavenumber of the cylinder, a freedom that is absent in a sphere \citep[\S3.2.1]{vidal2026did}. These calculations should be extended to a rotating, viscous, spherical core--BMO system to determine which pairs in its discrete spectrum, if any, are close enough to resonance to grow.

\section*{Declaration of interests} The author reports no conflict of interest.
\section*{Data availability statement} The code and data used to generate the figures are available on Zenodo \citep{code-repo} at \url{https://doi.org/10.5281/zenodo.25150275}.
\section*{Author ORCiDs} R.F.~Katz \href{https://orcid.org/0000-0001-8746-5430}{0000-0001-8746-5430}
\section*{Use of artificial intelligence} Artificial intelligence was used interactively to develop the calculations in the appendices and write the code to produce the figures. It was also used in checking and revising the manuscript. The author is responsible for any errors.

\appendix

\section{Boundary-condition matrix for the eigenvalue problem}\label{sec:eig-bc-matrix}

The four boundary conditions \eqref{eq:boundary-conditions-nd-eig} can be written in terms of the linear system  $\eig{\mathbf{M}}\,\eig{\mathbf{x}} = \boldsymbol{0}$ where
\begin{equation}
    \eig{\mathbf{M}}\equiv \begin{bmatrix}
        0 & \eigmatB(\cR) & \eigmatC(\cR) & 0 \\[1mm] 
        \eigmatB(1) & -\eigmatB(1) & -\eigmatC(1) & 0 \\[1mm]
         -\eig{\alpha} & \eig{\beta} & \eig{\gamma} & \eig{\zeta} \\[1mm]
        \eigmatB(1) & 0 & 0 & \eig{\xi} 
    \end{bmatrix}.
\end{equation}
The entries in this matrix depend on whether the mode frequency $\eig{\freq}$ is subinertial or superinertial.  They are
\begin{subequations}
    \begin{align}
        \eigmatB(r) &\equiv \begin{cases}
            \frac{m}{r}(1-\Omom) J_m(\kappa_j r) - \kappa_j J_{m+1}(\kappa_j r) & \textrm{subinertial},\\
            \frac{m}{r}(1-\Omom) I_m(\mu_j r) + \mu_j I_{m+1}(\mu_j r) & \textrm{superinertial},
        \end{cases}\\
        \eigmatC(r) &\equiv \begin{cases}
            \frac{m}{r}(1-\Omom) Y_m(\kappa_j r) - \kappa_j Y_{m+1}(\kappa_j r) & \textrm{subinertial},\\
            \frac{m}{r}(1-\Omom)K_m(\mu_j r) - \mu_j K_{m+1}(\mu_j r) & \textrm{superinertial},
        \end{cases}
    \end{align}
    \begin{equation}
        \begin{cases}
           \eig{\alpha} \equiv \frac{\eig{\freq}}{k_j}J_m(\kappa_j),\quad
            \eig{\beta} \equiv \frac{\eig{\freq}\roc}{k_j}J_m(\kappa_j),\quad
            \eig{\gamma} \equiv \frac{\eig{\freq}\roc}{k_j}Y_m(\kappa_j) & \textrm{subinertial}, \\[1mm]
           \eig{\alpha} \equiv \frac{\eig{\freq}}{k_j}I_m(\mu_j),\quad
            \eig{\beta} \equiv \frac{\eig{\freq}\roc}{k_j}I_m(\mu_j),\quad
            \eig{\gamma} \equiv \frac{\eig{\freq}\roc}{k_j}K_m(\mu_j) & \textrm{superinertial},
        \end{cases}
    \end{equation}
    \begin{equation}
        \label{eq:restore-coef-unforced}
        \eig{\zeta} \equiv (1-\roc)\left[2-\rot^2 - 4(1-\roc)I_m(|k_j|)K_m(|k_j|)\right],
        \quad \eig{\xi} \equiv k_j\eig{\freq}(\Omom^2-1).
    \end{equation}
\end{subequations}
The dispersion relation associated with the eigenmodes is obtained by setting $\det\eig{\mathbf{M}} = 0$ to give
\begin{equation}
    \label{eq:dispersion-relation}
    \left( \eig{\alpha} + \frac{\eigmatB(1)\eig{\zeta}}{\eig{\xi}} \right)
    \left[ \eigmatB(1)\eigmatC(\cR) - \eigmatB(\cR)\eigmatC(1) \right]
    + \eigmatB(1)\left[ \eig{\gamma}\eigmatB(\cR) - \eig{\beta} \eigmatC(\cR) \right]
    = 0.
\end{equation}
This equation cannot be solved analytically for $\eig{\freq}(m_j,k_j)$.  Asymptotic reductions are possible in some regimes.

\section{Interaction brackets} \label{sec:interaction-brackets}

Here I expand the interaction brackets $\eig{\vec{F}}$ and $\eig{G}$ that are defined in equations~\eqref{eq:interaction-brackets-def}. Recall that 
\begin{subequations}
    \begin{align}
        2\tide{\vec{\vel}}(r,\varphi,t) &= \tide{\vec{U}}(r)\exp[2\ii(\varphi + \freq t)] + \cnj{\tide{\vec{U}}}(r)\exp[-2\ii(\varphi + \freq t)]\qquad &&\textrm{with}\quad \tide{\vec{U}} = [\tide{U},\,\tide{V},\,0]^\transpose,\\
        \eig{\vec{\vel}}(\vec{r},t) &= \eig{\vec{U}}(r)\exp[\ii(m_j\varphi + k_jz - \eig{\freq}t)], \qquad&&\textrm{with}\quad \eig{\vec{U}} = [\eig{U},\,\eig{V},\,\eig{W}]^\transpose.
    \end{align}
\end{subequations}
Group the phase factors to define radial profiles $\eig{\vec{f}}^{(s)}(r)$, where $s=\pm1$ is the sign of the tidal harmonic. The Fourier factors are separated as
\begin{align}
    \eig{\vec{F}} \equiv \; &\eig{\vec{f}}\plus(r)\exp\left\{\ii[(m_j+2)\varphi + k_jz + (2\freq - \eig{\freq})t]\right\} \; + \notag\\ 
    &\eig{\vec{f}} \minu(r)\exp\left\{\ii[(m_j-2)\varphi + k_jz - (2\freq + \eig{\freq})t]\right\}.
\end{align}
Using $\eig{\vec{F}} = \tide{\vec{\vel}} \cdot\Grad\eig{\vec{\vel}} + \eig{\vec{\vel}} \cdot\Grad\tide{\vec{\vel}},$ I obtain
\begin{subequations}
    \begin{align}
        \eig{\vec{f}}\plus(r) &= \frac{1}{2r}\begin{bmatrix}r\infd_r \!\left(\tide{U}\eig{U}\right) + \ii m_j\tide{V}\eig{U}+2 \eig{V}\left(\ii\tide{U}-\tide{V}\right) \\[1em] \tide{U}\infd_r\!\left(r\eig{V}\right) + \eig{U}\infd_r\!\left(r\tide{V}\right) +\ii(m_j+2)\tide{V}\eig{V}\\[1em]r\tide{U}\infd_r\eig{W}+\ii m_j\tide{V}\eig{W}\end{bmatrix},\\[1em]\eig{\vec{f}}\minu(r) &= \frac{1}{2r} \begin{bmatrix} r\infd_r\!\left(\cnj{\tide{U}} \eig{U}\right) +\ii m_j\cnj{\tide{V}}\eig{U} -2\eig{V}\left(\ii\cnj{\tide{U}} +\cnj{\tide{V}}\right)\\[1em]\cnj{\tide{U}}\infd_r\!\left(r\eig{V}\right) +\eig{U}\infd_r\!\left(r\cnj{\tide{V}}\right)+ \ii(m_j-2) \cnj{\tide{V}}\eig{V}\\[1em]r\cnj{\tide{U}}\infd_r\eig{W} +\ii m_j\cnj{\tide{V}}\eig{W} \end{bmatrix}.
    \end{align}
\end{subequations}
The interface bracket $\eig{G}$ has the same two Fourier factors, with coefficients $\eig{g}\plus$ and $\eig{g}\minu$, respectively. Using the displacement amplitudes $\tide{\icoef}$ and $\eig{\icoef}$ gives the following expressions, each evaluated separately on the core and BMO sides of the interface, 
\begin{subequations}
    \begin{align}
        \eig{g}\plus &= \frac12\left[\ii m_j\tide{V}\eig{\icoef} +2\ii\eig{V}\tide{\icoef}- \eig{\icoef}\infd_r\tide{U}- \tide{\icoef}\infd_r\eig{U} \right]_{r=1^\pm}, \\ 
        \eig{g}\minu&=\frac12\left[\ii  m_j\cnj{\tide{V}}\eig{\icoef} -2\ii\eig{V}\cnj{\tide{\icoef}}- \eig{\icoef}\infd_r\cnj{\tide{U}}- \cnj{\tide{\icoef}} \infd_r\eig{U}\right]_{r=1^\pm}.
    \end{align}
\end{subequations}
I use these to evaluate the interface bracket in calculating the coupling matrices in \S\ref{sec:projection}.

\section{Energy, projection and the coupling matrices} 
\label{sec:projection}

This appendix develops the projection $\proj$ of the tidal--perturbation interaction onto a single eigenmode and derives explicit forms for the coupling matrices $C_{ij}$ and $D_{ij}$. The aim is to distinguish the secular change in an eigenmode's amplitude from the bounded correction to its fields. The conserved energy of the unforced problem provides a way to measure the contribution of a chosen mode, accounting for both its flow and its interface displacement. Applying this measure to the mixed-order equations, I show that a bounded correction makes no contribution to the mean balance. The remaining resonant tidal forcing determines the slow evolution of the mode amplitude.

\subsection{Energy pairing and adjoints}
\label{sec:adjoints}

I exploit the conservation property of a quadratic perturbation energy to form eigenmode adjoints. Introduce the reduced pressure $\eig{\Pi} \equiv \eig{p} + \rho_0\eig{\Phi}$ into the unforced momentum equation~\eqref{eq:euler-nd-governing-eig}. Then dot this equation for mode~$j$ with $\rho_0\cnj{\eignoj{\vec{\vel}}_i}$ and dot the conjugate equation for mode~$i$ with $\rho_0\eig{\vec{\vel}}$. Summing these two equations and invoking incompressibility gives $ \partial_t \left(\rho_0\cnj{\eignoj{\vec{\vel}}_i} \cdot\eig{\vec{\vel}}\right) + \Div\left(\cnj{\eignoj{\vec{\vel}}_i}\eig{\Pi} + \eig{\vec{\vel}} \cnj{\eignoj{\Pi}_i}\right) = 0,$ which applies within each of the two fluids.  Integrating separately over each of these subdomains, using the divergence theorem, imposing the no-penetration condition at $r=\cR$, and summing gives
\begin{equation}
    \label{eq:cross-conj-euler-eig-integrated}
    {\infd_t}\int_V \rho_0\cnj{\eignoj{\vec{\vel}}_i}\cdot\eig{\vec{\vel}}\,\infd V
    - \int_S \rhat\cdot\jump{\cnj{\eignoj{\vec{\vel}}_i}\eig{\Pi}
    + \eig{\vec{\vel}}\cnj{\eignoj{\Pi}_i}}\,\infd S = 0,
\end{equation}
where $V$ is the volume out to $r=\cR$ and $S$ is the cylinder at $r=1$.  Here and throughout this appendix, integration with respect to $z$ is interpreted as a mean taken over the infinite axial line (or a common period when one exists).  By Fourier orthogonality, the integrals in \eqref{eq:cross-conj-euler-eig-integrated} are non-trivial only if modes $i$ and $j$ share the same $(m,k)$ wavenumbers.

Now, assuming a common $(m,k)$ between the modes, I use two interface conditions: continuity of the radial velocity component, $\rhat\cdot\jump{\eig{\vec{\vel}}}=0$, and the kinematic condition $\rhat\cdot\eig{\vec{\vel}}\vert_{r=1} = \partial_t\eig{\eta}$. Then, combining the interface stress-balance condition \eqref{eq:stress-bc-dimensional} with eigenmode gravity potential \eqref{eq:soln-gravity-eig} gives $\jump{\eig{\Pi}} = -\eig{\eta}\jump{\partial_r p_0} + \jump{\rho_0}\eig{\Phi}(1) = -\eig{\zeta}\eig{\eta}$ for interface-restoring coefficient $\eig{\zeta}$. Since the modes share $(m,k)$, their restoring coefficients are equal, and the two interface terms combine into a single time derivative. Substituting these conditions into \eqref{eq:cross-conj-euler-eig-integrated} gives
\begin{equation}
    \label{eq:energy-functional}
    \infd_t\energyadj_i[\eig{\vec{\vel}},\eig{\eta}]=0, 
    \qquad\textrm{where}\qquad 
    \energyadj_i[\vec{X},Y] \equiv \int_V \rho_0\cnj{\eignoj{\vec{\vel}}_i}\cdot{\vec{X}}\,\infd V
    + \eignoj{\zeta}_i\int_S \cnj{\eignoj{\eta}_i}{Y}\,\infd S
\end{equation}
is the energy pairing with eigenmode $i$. Because of the temporal Fourier factor in the eigenmodes, this equation implies $\infd_t\energyadj_i[\eig{\vec{\vel}},\eig{\eta}] = \ii(\eigfreq_i-\eig{\freq})\energyadj_i [\eig{\vec{\vel}},\eig{\eta}] = 0$. Thus the energy pairing vanishes for modes of distinct frequency. For pairing between distinct modes of the same frequency, I adjust the modes\footnote{When independent modes share the same $(m,k,\eigfreq)$, I take linear combinations of those modes.} so that the energy pairing vanishes. Setting $i=j$, the self-pairing gives twice the conserved quadratic perturbation energy, which I use to define a normalisation factor
\begin{equation}
    N_i \equiv \energyadj_i [\eignoj{\vec{\vel}}_i, \eignoj{\eta}_i] = \int_V \rho_0 \left| \eignoj{\vec{\vel}}_i \right|^2\,\infd V + \eignoj{\zeta}_i\int_S \left| \eignoj{\eta}_i \right|^2 \,\infd S \ne 0.
\end{equation}
Finally, I evaluate the energy pairing with the complex conjugate of mode $j$. This conjugate mode is itself an unforced eigenmode, but it is not counted separately among the indexed test modes. The orthogonality established above therefore gives $\energyadj_i [\cnj{\eig{\vec{\vel}}}, \cnj{\eig{\eta}}]=0$ for every indexed mode $i$. 

The two cases can be summarised as 
\begin{equation}
    \label{eq:adjoint-properties}
    \frac{\energyadj_i[\eig{\vec{\vel}}, \eig{\eta}]}{N_i} = \delta_{ij},\qquad 
    \frac{\energyadj_i[\cnj{\eig{\vec{\vel}}}, \cnj{\eig{\eta}}]}{N_i} = 0.
\end{equation}
The normalised energy pairing $\energyadj_i[\cdot,\cdot]/N_i$ thus satisfies the mode-separation conditions required of the adjoint: it selects mode $i$ with unit weight and rejects every other indexed mode and the conjugate of every indexed mode. I next use the energy pairing in the mixed-order balance to construct the resonant adjoint projection $\proj_i$, and hence to obtain the coupling matrices $C_{ij}$ and $D_{ij}$.

\subsection{The mixed-order balance for mode $i$}

I now repeat the calculation leading to \eqref{eq:cross-conj-euler-eig-integrated}, replacing the equation for mode $j$ by the mixed-order momentum equation. The aim is to combine the terms linear in the correction into a fast-time derivative of its energy pairing with mode~$i$. In particular, I form $\rho_0\cnj{\eignoj{\vec{\vel}}_i} \cdot\eqref{eq:euler-nd-psi-eps} + \rho_0\eigtide{\vec{\vel}} \cdot\cnj{\eqref{eq:euler-nd-governing-eig}}$. The Coriolis terms cancel, giving
\begin{equation}
    \label{eq:cross-conj-euler-psi-eps}
    \partial_t\left(\rho_0\cnj{\eignoj{\vec{\vel}}_i}\cdot\eigtide{\vec{\vel}}\right) + \Div\left(\cnj{\eignoj{\vec{\vel}}_i} \eigtide{\Pi} + \eigtide{\vec{\vel}} \cnj{\eignoj{\Pi}_i}\right) = -\rho_0\cnj{\eignoj{\vec{\vel}}_i}\cdot
    \left(\partial_\tau \eignoj{\vec{\vel}}+\eignoj{\vec{F}}\right).
\end{equation}
Again integrating separately over each fluid subdomain, using the divergence theorem, imposing the no-penetration condition at $r=\cR$, and summing gives
\begin{equation}
    \label{eq:cross-conj-euler-psi-eps-integrated}
    \infd_t\int_V \rho_0\cnj{\eignoj{\vec{\vel}}_i} \cdot\eigtide{\vec{\vel}}\,\infd V - \int_S \rhat\cdot \jump{\cnj{\eignoj{\vec{\vel}}_i} \eigtide{\Pi} + \eigtide{\vec{\vel}} \cnj{\eignoj{\Pi}_i}}\, \infd S = -\int_V \rho_0 \cnj{\eignoj{\vec{\vel}}_i}\cdot \left(\partial_\tau\eignoj{\vec{\vel}} + \eignoj{\vec{F}}\right)\,\infd V.
\end{equation}
Fourier orthogonality selects the $(m,k)_i$ component of the full mixed-order balance. I identify the contributions of individual modes and their conjugates to this component below. I now use the interface conditions to evaluate the two surface fluxes in \eqref{eq:cross-conj-euler-psi-eps-integrated}. The final result arrives in equation~\eqref{eq:energy-equation-psi-eps}.

Because $\rhat\cdot\eignoj{\vec{\vel}}_i$ is continuous across the interface, the first surface integrand in \eqref{eq:cross-conj-euler-psi-eps-integrated} becomes $\rhat\cdot\cnj{\eignoj{\vec{\vel}}_i} \jump{\eigtide{\Pi}}$. I therefore use the mixed-order stress-jump condition \eqref{eq:stress-cont-psi-eps}. To eliminate $\eigtide{\Phi}$ from this condition, I solve \eqref{eq:poisson-nd-psi-eps} for a single Fourier component $(m,k)$ with $k\ne0$. This obtains
\begin{equation}
    \eigtide{\Phi}(r) = -4(1-\roc)\begin{cases}
        I_m(|k|r)\left[\eigtide{\eta} K_m(|k|) + \eignoj{\eta} \tide{\eta}\left(K_m(|k|) + |k|K_m'(|k|)\right) \right] & r<1, \\
        K_m(|k|r)\left[\eigtide{\eta} I_m(|k|) + \eignoj{\eta} \tide{\eta}\left(I_m(|k|) + |k|I_m'(|k|)\right)\right] & r>1,
    \end{cases}
\end{equation}
where a prime denotes an argument derivative and the $(m,k)$ Fourier component of the displacement product is implied. The interface jump for component $(m,k)$ is then
\begin{align}
    \label{eq:grav-jump-psi-eps}
    \jump{\rho_0\eigtide{\Phi}} &= 4(1-\roc)\left[\eigtide{\eta}\mathcal{K}_1 + \eignoj{\eta} \tide{\eta}\,\mathcal{K}_{2}\right], \qquad\textrm{where}\\ 
    &\mathcal{K}_{1} \equiv (1-\roc)I_m(|k|)K_m(|k|), \nonumber\\
    &\mathcal{K}_{2} \equiv \left[ I_m(|k|)\left(K_m(|k|) + |k|K_m'(|k|)\right) - \roc K_m(|k|)\left(I_m(|k|) + |k|I_m'(|k|)\right)\right]. \nonumber
\end{align}
Then combining \eqref{eq:grav-jump-psi-eps} and \eqref{eq:stress-cont-psi-eps}, with $\jump{\infd_rp_0} = (1-\roc)(2-\rot^2)$ and $\jump{\infd_{rr}p_0} = (1-\roc)(2 + 4\roc -\rot^2)$, I obtain
\begin{align}
    \jump{\eigtide{\Pi}} &= -\eignoj{\zeta}_i\eigtide{\eta} - {\mathcal{F}}, \quad\textrm{where} \\
    &\eignoj{\zeta}_i \equiv (1-\roc)\left[2 - \rot^2 - 4\mathcal{K}_1\right], \nonumber\\
    &\mathcal{F} \equiv  \eignoj{\eta} \jump{\partial_r\tide{p}} +  \tide{\eta} \jump{\partial_r\eignoj{p}} + \tide{\eta}\eignoj{\eta}(1-\roc)\left[2 - \rot^2 + 4(\roc - \mathcal{K}_2) \right]. \nonumber
\end{align}
Note that $\eignoj{\zeta}_i$ is the interface restoring coefficient \eqref{eq:restore-coef-unforced} of unforced modes. The second surface integrand in \eqref{eq:cross-conj-euler-psi-eps-integrated} is treated by expanding and rearranging the jump to give $\jump{\cnj{\eignoj{\Pi}_i}}\left.\eigtide{\vec{\vel}}\right|_{1^-}
+ \jump{\eigtide{\vec{\vel}}}\left.\cnj{\eignoj{\Pi}_i}\right|_{1^+}$. Then use the eigenmode interface conditions to write $\jump{\cnj{\eignoj{\Pi}_i}} = -\eignoj{\zeta}_i\cnj{\eignoj{\eta}_i}$.

Using the results of the previous paragraph, the surface integrand $\rhat\cdot \jump{ \cnj{\eignoj{\vec{\vel}}_i} \eigtide{\Pi} + \eigtide{\vec{\vel}} \cnj{\eignoj{\Pi}_i}}$ in \eqref{eq:cross-conj-euler-psi-eps-integrated} becomes $\rhat\cdot\left[-\eignoj{\zeta}_i \left(\eigtide{\eta} \cnj{\eignoj{\vec{\vel}}_i} + \cnj{\eignoj{\eta}_i} \left.\eigtide{\vec{\vel}}\right|_{1^-}\right) - \cnj{\eignoj{\vec{\vel}}_i}\mathcal{F} + \jump{\eigtide{\vec{\vel}}} \left.\cnj{\eignoj{\Pi}_i} \right|_{1^+}\right]$. To simplify further, I combine the kinematic conditions for the mixed-order correction \eqref{eq:bcs-nd-psi-eps-kinematic} and test mode $i$, following the same procedure as for the momentum equation \eqref{eq:cross-conj-euler-eig-integrated}. In particular, I form $\eignoj{\zeta}_i \cnj{\eignoj{\eta}}_i \times\eqref{eq:bcs-nd-psi-eps-kinematic} + \eignoj{\zeta}_i\eigtide{\eta} \times \cnj{\left(\partial_t\eignoj{\eta}_i = \rhat\cdot\eignoj{\vec{\vel}}_i|_1 \right)}$.  This gives
\begin{equation}
    \rhat\cdot \eignoj{\zeta}_i\left(\eigtide{\eta} \cnj{\eignoj{\vec{\vel}}_i} + \cnj{\eignoj{\eta}_i} \eigtide{\vec{\vel}}|_{1^-} \right) = \partial_t \left(\eignoj{\zeta}_i \cnj{\eignoj{\eta}_i}\eigtide{\eta}\right) + \eignoj{\zeta}_i\cnj{\eignoj{\eta}_i} \left(\partial_\tau \eignoj{\eta}+ \eignoj{G}|_{1^-}\right).
\end{equation}
Using this result, the surface integrand in \eqref{eq:cross-conj-euler-psi-eps-integrated}, including the minus sign before the integral, becomes $\partial_t\left(\eignoj{\zeta}_i \cnj{\eignoj{\eta}_i}\eigtide{\eta}\right) + \eignoj{\zeta}_i\cnj{\eignoj{\eta}_i} \left(\partial_\tau\eignoj{\eta}+\eignoj{G}|_{1^-}\right) + \rhat\cdot \left[ \cnj{\eignoj{\vec{\vel}}_i} \mathcal{F} - \jump{\eigtide{\vec{\vel}}} \left.\cnj{ \eignoj{\Pi}_i}\right|_{1^+}\right].$
Substituting this expression into \eqref{eq:cross-conj-euler-psi-eps-integrated}, using $\jump{\rhat\cdot\eigtide{\vec{\vel}}}=\jump{\eignoj{G}}$ from \eqref{eq:bcs-nd-psi-eps}, and collecting terms into the energy pairings defined in \eqref{eq:energy-functional}, I obtain
\begin{equation}
    \label{eq:energy-equation-psi-eps}
    \infd_t \energyadj_i [\eigtide{\vec{\vel}},\eigtide{\eta}] + \infd_\tau \energyadj_i [\eignoj{\vec{\vel}}, \eignoj{\eta}] = \int_S \left(\jump{\eignoj{G}} \left.\cnj{\eignoj{\Pi}_i}\right|_{1^+} - \rhat\cdot \cnj{\eignoj{\vec{\vel}}_i}\mathcal{F} \right)\,\infd S -\energyadj_i[\eignoj{\vec{F}},\eignoj{G}|_{1^-}],
\end{equation}
where the $\partial_\tau$ moves out front of the second term because it is strictly a slow-time derivative under which the adjoint is constant.

On the left-hand side of equation~\eqref{eq:energy-equation-psi-eps} are two terms representing possible secular responses: evolution of the mixed-order correction on the fast time $t$, and evolution of the eigenmode amplitudes on the slow time $\tau$. On the right-hand side is tidal forcing paired with test mode $i$. As written, equation~\eqref{eq:energy-equation-psi-eps} does not yet determine the slow evolution of the eigenmode amplitudes. I achieve this by requiring the mixed-order correction to remain bounded as fast time $t$ advances, at fixed slow time $\tau$.

\subsection{Fast-time averaging and the coupling matrices}

My aim is to obtain an equation for $\dot{a}_i$ without solving for the mixed-order correction. I define the fast-time mean at fixed $\tau$ as
\begin{equation}
    \label{eq:fast-time-mean-def}
    \fasttimemean[q] \equiv \lim_{t_\av\to\infty} \frac{1}{t_\av}\int_0^{t_\av} q(t,\tau)\,\infd t
\end{equation}
and apply it to \eqref{eq:energy-equation-psi-eps}. Integrating the first term on the left gives the difference between the endpoint values of the energy pairing with the correction, divided by $t_\av$. Because the correction is bounded at fixed $\tau$, this quotient tends to zero as $t_\av\to\infty$. Thus the correction itself need not vanish, but it makes no contribution to the mean balance. I next show how the remaining balance determines the slow evolution of the eigenmode amplitudes from the resonant part of the tidal forcing.

Substituting the mode expansion~\eqref{eq:growing-modes-set} into the averaged balance $\fasttimemean[\eqref{eq:energy-equation-psi-eps}]$, the mode-separation conditions \eqref{eq:adjoint-properties} reduce the left-hand side to $N_i\dot{a}_i/2$. The amplitudes on the right can be taken outside the fast-time mean. Cancelling the common factor of $1/2$ and dividing by $N_i$ gives
\begin{equation}
    \label{eq:averaged-balance}
    \dot{a}_i = -\smallsumj \left[
        a_j\proj_i[\eig{\vec{F}},\eig{G},\mathcal{F}_j]
        + \cnj{a_j}\proj_i[\cnj{\eig{\vec{F}}},\cnj{\eig{G}},\cnj{\mathcal{F}_j}]
    \right].
\end{equation}
Here $\mathcal{F}_j$ is the pressure and self-gravity forcing obtained by substituting mode $j$ for the perturbation in $\mathcal{F}$. The resonant adjoint projection $\proj_i$ acting on the forcing terms is
\begin{equation}
    \label{eq:projection-operator}
    \proj_i[\vec{X},Y,Z] \equiv \frac{1}{N_i}\fasttimemean\!\left[
        \energyadj_i[\vec{X},\left.Y\right|_{1^-}]
        - \int_S \left( \jump{Y}\left. \cnj{\eignoj{\Pi}_i}\right|_{1^+} -  \rhat\cdot\cnj{\eignoj{\vec{\vel}}_i}Z \right)\,\infd S
    \right].
\end{equation}
Comparing the averaged balance~\eqref{eq:averaged-balance} with the amplitude equation~\eqref{eq:amplitude-equation} in the main text, I identify the direct and conjugate coupling coefficients as
\begin{equation}
    D_{ij} \equiv \proj_i[\eig{\vec{F}},\eig{G},\mathcal{F}_j],
    \qquad
    C_{ij} \equiv \proj_i[\cnj{\eig{\vec{F}}},\cnj{\eig{G}},\cnj{\mathcal{F}_j}].
\end{equation}
In both coefficients, $\proj_i$ selects the $(m,k)_i$ Fourier component of its input. The spatial selection criteria~\eqref{eq:mode-selection-criteria} determine which tidal harmonics can contribute to the forcing in this component. For $C_{ij}$, the input forcing is conjugated before this selection, so the selected component is the conjugate of the $(-m,-k)_i$ component of the original forcing. The test-mode factors in $\proj_i$ are unchanged.

When the spatial selection criteria~\eqref{eq:mode-selection-criteria} are satisfied, the spatial phases cancel in the projection onto mode~$i$. The remaining phase, $\detune t$, is the temporal phase of the tidal harmonic plus that of mode~$j$ (or its conjugate), minus that of mode~$i$. Thus $\detune$ is the signed combination of the three frequencies given by \eqref{eq:detuning-def}. Most of the calculations assume exact resonance, for which $\detune=0$ and the phase factor is unity. For a small nonzero detuning, $\detune=O(\psi)$, I write the phase factor as $\e^{\ii(\detune/\psi)\tau}$ before taking the fast-time mean. It is constant at fixed $\tau$ and therefore survives the average. For $|\detune|\gg\psi$, the phase varies rapidly on the amplitude-evolution timescale and the coupling averages out at leading order. The effect of detuning on growth is given by \eqref{eq:inviscid-growth-rate}.

\section{Subharmonic mode-family asymptotics}
\label{sec:asymptotics}

My aim is to derive the net growth asymptotes~\eqref{eq:net-growth-asymptotics} for subharmonic pairs by calculating their inviscid growth and viscous damping. I consider conjugate-coupled self-pairs with $m_1=m_2=m=-1$ and $k_1=-k_2=k>0$. The modes are related by axial reflection and hence have equal damping rates, $\lambda_1=\lambda_2\equiv\lambda$. With the same normalisation, their coupling coefficients satisfy $C_{12}=C_{21}$. For $\orbit=0$ and exact subharmonic resonance, $\eigfreq_1=\eigfreq_2=\freq=\rot>0$ and $\detune=0$, so the net growth rate is $\gamma_\net=\psi|C_{12}|-\lambda$. I obtain $C_{12}$ by reducing the projection $\proj_i[\cnj{\eig{\vec{F}}}, \cnj{\eig{G}}, \cnj{\mathcal{F}_j}]$ to its resonant radial terms. For damping, I take viscosity small enough that the Stokes layers dominate bulk dissipation. The remaining losses depend on the tangential velocity at the outer wall and the tangential-velocity jump across the core--BMO interface, with the same mode normalisation as in the projection.

For these subharmonic pairs, the selection criteria~\eqref{eq:mode-selection-criteria} retain only the $s=-1$ tidal harmonic acting on the conjugate of mode~$j$. At exact resonance, the spatial and temporal phases cancel against those of the conjugate test mode, so fast-time averaging leaves the radial integrand unchanged. I denote the selected radial coefficients of the three conjugated forcing inputs by $\eig{\vec{f}},\,\eig{g},\,\mathcal{F}_j$. For the bulk and kinematic coefficients, I evaluate the $(+)$ brackets of Appendix~\ref{sec:interaction-brackets} for mode~$j$ and conjugate the result. The tidal displacement amplitude $\tide{\icoef}$ is real by \eqref{eq:tide-soln-coefs} and is therefore unchanged by conjugation. The radial projection is then
\begin{equation}
    \label{eq:radial-projection}
    C_{ij} = \frac{2\pi}{N_i}\left[\int_0^\cR \rho_0 \cnj{\eignoj{\vec{U}}_i} \cdot\eignoj{\vec{f}}_j \,r\,\infd r - \jump{\cnj{\eignoj{\Pi}_i} \eignoj{g}_j} + \cnj{\eignoj{U}_i}(1) \mathcal{F}_j\right],
\end{equation}
where the jump is taken at $r=1^\pm$ (as usual) and I have simplified using $\jump{\eignoj{\Pi}_i} = -\eignoj{\zeta}_i\eignoj{h}_i$, derived from the unforced continuity of stress in \eqref{eq:boundary-conditions-nd-eig}, and the eigenmode gravity solution~\eqref{eq:soln-gravity-eig}. Thus the coupling coefficient depends on the radial structure functions $\tide{\vec{U}}(r)$ and $\eig{\vec{U}}(r)$ and their gradients (for $\eig{\vec{f}}$), as well as interface reduced pressures $\eig{\Pi}$ and displacements (for $\eig{g}$ and $\mathcal{F}_j$).

The total damping rate from section~\ref{sec:viscous-damping} can also be simplified. At subharmonic resonance, $\eigfreq = \rot$ and hence $\delta_C = \sqrt{2E}$ and $\delta_O = \sqrt{2E\noc}$. I assume that $\delta_O\ll\cR-1$ such that the two viscous boundary layers in the BMO don't overlap. When bulk damping is negligible (as it will be below), adding equations~\eqref{eq:lambda-wall} and \eqref{eq:lambda-interface} gives
\begin{equation}
    \label{eq:common-damping}
    \lambda \simeq \frac{2\pi}{N_i}\frac{|\rot|}{2}
    \left[\cR\roc\delta_O\left|\eignoj{\vec{T}}_i(\cR)\right|^2
        + \delta_C\frac{\roc\sqrt{\noc}}{1+\roc\sqrt{\noc}}
        \left|\eignoj{\vec{T}}_i^O-\eignoj{\vec{T}}_i^C\right|^2 \right].
\end{equation}
Thus the damping depends on the tangential velocity at the outer wall and its jump across the core--BMO interface. Both follow from the same eigenmode profiles used to compute $C_{ij}$. Both $\lambda$ and $C_{ij}$ use the same energy normalisation, ${N_i}/{2\pi} = \int_0^\cR \rho_0\left| \eignoj{\vec{U}}_i\right|^2 \,r\,\infd r + \eignoj{\zeta}_i\left| \eignoj{\icoef}_i\right|^2.$

I next develop asymptotic solutions of the tidal and eigenmode flows that yield analytical results for $\gamma_\net$. To facilitate this, I define 
\begin{equation}
    \cH \equiv \cR - 1, \qquad x \equiv (r-1)/\cH,
\end{equation}
where $\cH$ is the BMO thickness and $x$ is a local coordinate that measures normalised radial distance above the interface.  The asymptotic solutions are obtained for $\cH\ll1$. Two useful Taylor expansions are
\begin{equation}
    \label{eq:expand-tide-geometry}
    \cR^4 - 1 = 4\cH + O(\cH^2), \qquad {\cR^4}/{r^3} = 1 + (4 - 3x)\cH + O(\cH^2).
\end{equation}

\subsection{Tidal-flow asymptotics}
\label{sec:asymptotics-tidal}

The tidal displacement (equivalently, the ellipticity) sets the flow amplitude and, ultimately, the energy available for eigenmode growth.

I express the BMO tidal profiles~\eqref{eq:tide-soln-vel-pres} in terms of the interface displacement $\tide{\icoef}$. No penetration at the outer wall fixes the relative weights of the two radial terms, and matching the radial velocity to the interface motion fixes their amplitude~\eqref{eq:boundary-conditions-nd-tide}. I differentiate the exact profiles before expanding, since differentiating only the leading velocity profiles can miss terms needed in the interaction brackets. Substituting \eqref{eq:expand-tide-geometry} gives the following profiles and derivatives, exact in the core and to leading order in $\cH$ in the BMO,
\begin{equation}
    \tide{U}=2\ii\rot\tide{\icoef}\begin{cases}r,\\1-x,\end{cases}
    \tide{V}=\rot\tide{\icoef}\begin{cases}-2r,\\1/\cH,\end{cases}
    \partial_r\tide{U}=2\ii\rot\tide{\icoef}
    \begin{cases} 1, & r\leq 1,\\ -1/\cH, & 1<r\leq\cR,\end{cases}
    \qquad \partial_r(r\tide{V})=2\ii\tide{U}.
\end{equation}
The radial tidal velocity falls from its interface value to zero across the BMO. At fixed $\tide{\icoef}$, both $\partial_r\tide{U}$ and $\tide{V}$ are therefore enhanced by $1/\cH$. In contrast, the exact identity $\partial_r (r\tide{V}) = 2\ii\tide{U}$ shows that this derivative is not enhanced. This distinction determines which tidal terms contribute at leading order to the projection. Moreover, the tidal displacement $\tide{\eta}$ can contribute to the kinematic forcing $\eig{g}$ at leading order even when the eigenmode displacement is negligible. Its amplitude $\tide{\icoef}$ is that of the dynamic tide, and the thin-BMO expansion requires $\psi|\tide{\icoef}|\ll\cH$. To estimate the mixed pressure forcing $\mathcal{F}_j$, I also need the jump in $\partial_r\tide{P}$ at $r=1$. For $\orbit=0$, differentiating \eqref{eq:tide-soln-pressure} gives $\partial_r\tide{P}=\rho_0[2r-\partial_r\tide{F}+2\rot\tide{V}-2\ii\rot\tide{U}]$.

\subsection{Eigenmode asymptotics and net growth rate}
\label{sec:asymptotics-eig}

The calculation now requires the velocities, displacements and energies of the three eigenmode families. At leading order, the interface displacement is negligible for both inertial-mode families but must be retained for the interfacial mode. I first consider the BMO inertial and interfacial modes, which share the thin-BMO approximation, and then take the short-wavelength limit for the core inertial mode. In this section I suppress the mode index and use the member of the pair with $k>0$; axial reflection gives the other member. At subharmonic resonance $\eigfreq=\rot$, so the Bessel parameter of eq.~\eqref{eq:bessel-wavenumber-def} is $\kappa=\sqrt{3}k$. The axial velocity in the BMO is therefore the subinertial branch of \eqref{eq:eigmode-soln-W}, $\eignoj{W}(r)=\eignoj{b}J_m(\sqrt{3}k r)+\eignoj{c}Y_m(\sqrt{3}k r)$. 

\subsubsection{The BMO mode}
\label{sec:asymptotics-eig-BMO}

I seek a BMO inertial mode with a fixed number of radial half-wavelengths across the layer, so I take $\cH\to0$ with $k\cH$ approaching a finite, nonzero constant. This makes $kr\gg1$ throughout the BMO and, to leading order, $J_m(y)\propto\cos(y-\alpha)$ and $Y_m(y)\propto\sin(y-\alpha)$. Writing $y=\kappa r = \sqrt{3}k[\cR - \cH(1-x)]$ and absorbing the constant part of the phase into new coefficients $\eignoj{B}$ and $\eignoj{C}$, 
\begin{equation}
    \eignoj{W}(x) \simeq \eignoj{B}\cos\left[\sqrt{3}k\mathcal{H}(1-x)\right] + \eignoj{C}\sin\left[\sqrt{3}k\mathcal{H}(1-x)\right].
    \label{eq:bmo-axial-standing-wave}
\end{equation}
For $m=-1$, \eqref{eq:eigmode-soln-UV} gives $\eignoj{U}(x)=\ii\bigl[\partial_x+2\cH/(1+\cH x)\bigr]\eignoj{W}/(3k\cH)$. No penetration at $x=1$ therefore requires $\partial_x\eignoj{W}=-(2\cH/\cR)\eignoj{W} = O(\cH)$ there. Hence the slope vanishes at leading order, selecting the cosine in \eqref{eq:bmo-axial-standing-wave}. 

At the interface, let $W_0\equiv\eignoj{W}|_{x=0^+}$. At fixed spin, the axial momentum balance~\eqref{eq:euler-nd-governing-eig} gives a BMO reduced pressure of order $|W_0|/k$. Away from core resonances, the core Bessel solution~\eqref{eq:eigmode-soln-W} and velocity reconstruction~\eqref{eq:eigmode-soln-UV} give a core pressure of order $|\eignoj{U}|/k$. With the restoring coefficient~\eqref{eq:restore-coef-unforced} bounded away from zero, the stress and kinematic conditions~\eqref{eq:boundary-conditions-nd-eig} then give $\eignoj{U}=O(|W_0|/k)$ at $x=0$. The same reconstruction therefore gives $\partial_x\eignoj{W}=O(\cH|W_0|)$ there. The wall-selected cosine in \eqref{eq:bmo-axial-standing-wave} thus has zero slope at the interface to leading order, requiring $\sqrt{3}k\cH\simeq\ell\pi$ for $\ell=1,2\ldots$.

At the allowed wavenumbers, eq.~\eqref{eq:bmo-axial-standing-wave} can then be written as $\eignoj{W}(x)\simeq W_0\cos(\ell\pi x)$. The leading radial velocity comes from differentiating this profile with respect to $x$. Using $\ell\pi/(3k\cH)\simeq 1/\sqrt{3}$ gives $\eignoj{U}(x)\simeq -(\ii W_0/\sqrt{3})\sin(\ell\pi x)$. In the azimuthal reconstruction~\eqref{eq:eigmode-soln-UV}, the term proportional to $\eignoj{W}/k$ is subleading, leaving $\eignoj{V}(x)\simeq -2\ii\eignoj{U}(x)\simeq -(2W_0/\sqrt{3})\sin(\ell\pi x)$. The core kinetic energy and interfacial potential energy are both negligible. In the BMO, $r\,\infd r\simeq\cH\,\infd x$, and the squared sine and cosine each average to $1/2$ across the gap. Summing the three velocity contributions gives $N_i/(2\pi)\simeq\roc\cH|W_0|^2(1/6+2/3+1/2)=(4/3)\roc\cH|W_0|^2$.

The tangential velocity is predominantly axial at both BMO boundaries. Since the core velocity is subleading, the squared tangential-velocity jump at the interface and the squared tangential speed at the outer wall are both $|W_0|^2$ at leading order. Bulk damping is smaller than Stokes damping by $O(\delta_O/\cH)$. Substituting these boundary values and the normalisation above into \eqref{eq:common-damping}, with $\cR\simeq1$ and $\delta_O=\sqrt{\noc}\delta_C$, gives
\begin{equation}
    \label{eq:lambda-bmo-asymptotic}
    \lambda \simeq \frac{3|\rot|\delta_O}{8\cH}\frac{2+\roc\sqrt{\noc}}{1+\roc\sqrt{\noc}}
    \qquad\text{(BMO mode)}.
\end{equation}
The next step is to obtain the inviscid growth rate and hence the net rate.

Take $W_0$ real and use mode~1 as the input and its axial reflection, mode~2, as the test mode in \eqref{eq:radial-projection}. Substituting the thin-BMO profiles into the interaction brackets of Appendix~\ref{sec:interaction-brackets} and using $r\,\infd r\simeq\cH\,\infd x$, the BMO bulk integral has prefactor $-\ii\roc\rot\tide{\icoef}W_0^2$ and integrand $-\tfrac12\partial_x[(1-x)\cos(2\ell\pi x)]+\sin^2(\ell\pi x)$. The quantity in square brackets is $1$ at the interface and $0$ at the wall, so this term integrates to $1/2$. The squared sine also integrates to $1/2$. Thus half of the bulk integral comes from the interface endpoint.

Although the eigenmode displacement is small, the tide moves the interface across the radial-velocity gradient $\partial_r\eignoj{U}_1|_{1^+}\simeq-\ii kW_0$, giving $\eignoj{g}_1|_{1^+}\simeq-\ii k\tide{\icoef}W_0/2$. The reflected mode has $\eignoj{\Pi}_2|_{1^+}\simeq\roc\rot W_0/k$, so the BMO-side kinematic term in \eqref{eq:radial-projection} is $+\ii\roc\rot\tide{\icoef}W_0^2/2$. This cancels the contribution from the endpoint of the bulk integral, leaving $-\ii\roc\rot\tide{\icoef}W_0^2/2$ from the squared sine. 

Of the two interface forcings, only the kinematic forcing contributes at leading order. On the BMO side, $\eignoj{g}_1$ is $O(k|\tide{\icoef}W_0|)$ because the tide moves the interface across the steep eigenmode velocity gradient. The factor of $k$ offsets the $1/k$ in the test pressure. In the mixed stress forcing $\mathcal{F}_1$, the enhanced tidal pressure gradient instead multiplies the small eigenmode displacement, leaving $\mathcal{F}_1=O(|\tide{\icoef}W_0|)$. There is no corresponding enhancement to offset the small test velocity, so the mixed stress contribution is smaller by $O(1/k)$. The bulk and kinematic contributions from the core are also negligible at leading order.

Dividing the surviving bulk contribution by $N_2/(2\pi)$ gives $C_{21}\simeq-3\ii\rot\tide{\icoef}/(8\cH)$ and hence $\gamma\simeq3|\rot|\ellipticity/(16\cH)$. Subtracting the viscous damping rate~\eqref{eq:lambda-bmo-asymptotic} gives the net growth rate
\begin{equation}
    \label{eq:bmo-net-growth}
    \gamma_\net \simeq \frac{3|\rot|}{16\cH}
    \left[\ellipticity-2\delta_O\frac{2+\roc\sqrt{\noc}}{1+\roc\sqrt{\noc}}\right]
    \qquad\text{(BMO pair)}.
\end{equation}
This recovers the BMO row of \eqref{eq:net-growth-asymptotics}.

\subsubsection{The interface mode}
\label{sec:asymptotics-eig-interface}

Unlike the BMO inertial mode, the shallow interfacial mode does not require a standing wave across the gap. Instead, convergence of the tangential flow displaces the interface. I capture this limit by holding $k\ne0$ fixed as $\cH\to0$, so the BMO thickness is small compared with the tangential wavelength. As before, let $W_0=\eignoj{W}|_{x=0^+}$. The Bessel argument changes by only $\sqrt{3}k\cH$ across the gap, so the wall-conditioned solution~\eqref{eq:eigmode-soln-W} is uniform at leading order, $\eignoj{W}\simeq W_0$. The radial velocity is smooth and vanishes at the wall, so it is $O(\cH|W_0|)$ across the gap and the azimuthal reconstruction~\eqref{eq:eigmode-soln-UV} gives $\eignoj{V}\simeq-W_0/k$ for $m=-1$. To obtain the leading-order radial velocity, integrate continuity $\partial_r(r\eignoj{U})=-\ii(m\eignoj{V}+kr\eignoj{W})$ inward from the wall. With $r\simeq1$, $\eignoj{W}\simeq W_0$ and $\eignoj{V}\simeq-W_0/k$, the right-hand side is $-\ii(1+k^2)W_0/k$ at leading order. Integration gives $\eignoj{U}(x)\simeq\ii\cH(1-x)(1+k^2)W_0/k$. The kinematic condition~\eqref{eq:boundary-conditions-nd-eig} then gives $\eignoj{\icoef}\simeq-\cH(1+k^2)W_0/(k\rot)$.

Away from core resonances, the core axial velocity is $O(\cH|W_0|)$, so the axial momentum balance~\eqref{eq:euler-nd-governing-eig} makes the core reduced pressure negligible relative to the BMO value $\eignoj{\Pi}(1^+)\simeq\roc\rot W_0/k$. The stress condition~\eqref{eq:boundary-conditions-nd-eig} and gravity solution~\eqref{eq:soln-gravity-eig} give $\jump{\eignoj{\Pi}}=-\eignoj{\zeta}\eignoj{\icoef}$. Keeping only the BMO pressure in the jump and substituting the displacement above gives the shallow interfacial-resonance condition
\begin{equation}
    \label{eq:interfacial-shallow-resonance}
    \rot^2 \simeq \eignoj{\zeta}\cH(1+k^2)/\roc\qquad\textrm{(at subharmonic resonance)}.
\end{equation}
Thus at fixed $k$, subharmonic resonance requires $\rot^2=O(\cH)$ as the BMO thins. For $\orbit=0$, the tidal resonance condition~\eqref{eq:tidal-resonant-spin-freq} gives $\rot_\wedge^2\simeq\cH(1-\roc^2)/\roc$ in the thin-BMO limit. Thus both resonant spin frequencies scale as $\cH^{1/2}$ at fixed $k$, but they need not coincide.

The kinetic contribution to $N_i/(2\pi)$ comes from the nearly uniform tangential flow in the BMO and is $\roc\cH(1+k^2)|W_0|^2/k^2$ at leading order. The potential contribution is $\eignoj{\zeta} |\eignoj{\icoef}|^2 \simeq\eignoj{\zeta} \cH^2(1+k^2)^2|W_0|^2/(k^2\rot^2)$. Using the shallow resonance condition~\eqref{eq:interfacial-shallow-resonance} to eliminate $\rot^2$ makes this equal to the leading kinetic contribution. Thus $N_i/(2\pi)\simeq 2\roc\cH(1+k^2)|W_0|^2/k^2$.

The tangential flow is uniform across the BMO at leading order, and the core flow is negligible. Thus both the squared tangential speed at the wall and the squared tangential-velocity jump at the interface are $(1+k^2)|W_0|^2/k^2$. Using these values and the normalisation in~\eqref{eq:common-damping}, with $\cR\simeq1$ and $\delta_O=\sqrt{\noc}\delta_C$, gives
\begin{equation}
    \label{eq:lambda-interfacial-asymptotic}
    \lambda \simeq \frac{|\rot|\delta_O}{4\cH}\frac{2+\roc\sqrt{\noc}}{1+\roc\sqrt{\noc}}
    \qquad\text{(interfacial mode)}.
\end{equation}
At fixed $k$, the shallow profiles have no enhanced radial gradients, so bulk damping is smaller than Stokes damping by $O(\mathcal H\delta_O)$ and thus negligible at leading order.

Take $W_0$ real and use mode~1 as the input ($j$) and its axial reflection, mode~2, as the test mode ($i$). Using the brackets of Appendix~\ref{sec:interaction-brackets}, the azimuthal tide acting on the nearly uniform tangential flow gives $-\ii\roc\rot\tide{\icoef}W_0^2(1+k^2)/(2k^2)$ for the BMO bulk integral in \eqref{eq:radial-projection}.

In the BMO-side kinematic bracket $\eignoj{g}_1$, the two terms involving the eigenmode displacement cancel the term involving the eigenmode's radial-velocity gradient. What remains is advection of the tidal displacement by the eigenmode's azimuthal flow, giving $\eignoj{g}_1|_{1^+}\simeq+\ii\tide{\icoef}W_0/k$ after conjugation. The negative conjugate of the test-mode pressure $\eignoj{\Pi}_2|_{1^+}\simeq\roc\rot W_0/k$ then weights this forcing to give $-\ii\roc\rot\tide{\icoef}W_0^2/k^2$. This adds to the bulk integral (rather than cancelling it, as in \S\ref{sec:asymptotics-eig-BMO}).

On the shallow resonance curve~\eqref{eq:interfacial-shallow-resonance}, $\rot^2=O(\cH)$ prevents a $1/\cH$ enhancement of the tidal pressure gradient, so the mixed stress forcing $\mathcal{F}_1=O(|\rot\tide{\icoef}W_0|)$, weighted by the $O(\cH|W_0|)$ test radial velocity, contributes only $O(\cH)$ relative to the kinematic term. The core contributions are also negligible at leading order. Dividing the sum of the bulk and kinematic contributions by $N_2/(2\pi)$ gives $C_{21}$ and hence $\gamma = \psi|C_{21}| \simeq [|\rot|\ellipticity/(8\cH)](3+k^2)/(1+k^2)$. Subtracting the damping rate~\eqref{eq:lambda-interfacial-asymptotic} gives
\begin{equation}
    \label{eq:interfacial-net-growth}
    \gamma_\net \simeq \frac{|\rot|}{8\cH}
    \left[\ellipticity\frac{3+k^2}{1+k^2}
         -2\delta_O\frac{2+\roc\sqrt{\noc}}{1+\roc\sqrt{\noc}}\right]
    \qquad\text{(interfacial pair)}.
\end{equation}
This recovers the interfacial row of \eqref{eq:net-growth-asymptotics}.

\subsubsection{The core mode}
\label{sec:asymptotics-eig-core}

I take the short-wavelength limit $k\gg1$ at fixed BMO thickness and spin. This isolates core modes that only weakly displace the interface and allows comparison with the classical maximum inviscid growth rate for a cylinder \citep{kerswell2002elliptical}. A short wave needs little pressure to sustain a given axial velocity, with $\eignoj{\Pi}=\rot\eignoj{W}/k$ in the core by \eqref{eq:euler-nd-governing-eig}.

Let $W_C=\eignoj{W}(1^-)$. Away from BMO resonances, the BMO flow is of order the interface radial velocity. The stress and kinematic conditions~\eqref{eq:boundary-conditions-nd-eig} then give $\eignoj{\icoef}\simeq\rot W_C/(k\eignoj{\zeta})$ and hence $\eignoj{U}(1)=O(|W_C|/k)$. By \eqref{eq:eigmode-soln-UV}, this implies $\partial_r\eignoj{W}(1^-)=O(|W_C|)$, which constrains the phase of the regular axial profile $\eignoj{W}\propto J_{-1}(\sqrt{3}kr)$ in \eqref{eq:eigmode-soln-W}. Differentiating the large-argument cosine gives a slope of order $k|W_C|$ except near an extremum, so the small interface slope requires $\sqrt{3}k + \pi/4\simeq\ell\pi$. Normalising at $r=1$ gives
\begin{equation}
    \label{eq:core-axial-asymptotic}
    \eignoj{W}(r)\simeq W_C r^{-1/2}\cos\bigl[\sqrt{3}k(r-1)\bigr],
    \qquad k^{-1}\ll r\le1.
\end{equation}
Unlike in the thin BMO, the $r^{-1/2}$ envelope varies across the core and must be retained.

Away from the axis, differentiating \eqref{eq:core-axial-asymptotic} and retaining the leading term in $k$ gives $\eignoj{U}\simeq-\ii W_C\sin[\sqrt{3}k(r-1)]/\sqrt{3r}$ and $\eignoj{V}\simeq-2\ii\eignoj{U}$ by \eqref{eq:eigmode-soln-UV}. The central region $r=O(k^{-1})$ contributes only $O(|W_C|^2/k)$ to the normalisation, since its area is $O(k^{-2})$ and the regular Bessel velocities there are at most $O(k^{1/2}|W_C|)$. The BMO kinetic energy and interfacial potential energy are also negligible at leading order. In the core integral, the squared envelope contributes $1/r$, cancelling the $r$ in the radial measure, and averaging the squared sine and cosine gives $N_i/(2\pi)\simeq(4/3)|W_C|^2$. The two interface quantities needed below are the squared tangential speed $\big|\eignoj{\vec{T}}^C \big|^2 \simeq|W_C|^2$ and the radial-velocity gradient $\partial_r \eignoj{U}(1^-) \simeq- \ii kW_C$.

For the short-wavelength core mode, bulk damping is smaller than Stokes damping by $O(k^2\delta_C)$, so I take $k\gg1$ with $k^2\delta_C\ll1$. The outer-wall term in \eqref{eq:common-damping} is negligible because the BMO flow is weak, but the tangential-velocity jump across the interface has magnitude $|W_C|$ at leading order. Using this jump and the normalisation above gives
\begin{equation}
    \label{eq:lambda-core-asymptotic}
    \lambda \simeq \frac{3|\rot|\delta_C}{8} \frac{\roc\sqrt{\noc}} {1+\roc\sqrt{\noc}}  \qquad\text{(core mode)}.
\end{equation}
The finite viscous impedance of the BMO reduces the damping below the rigid-cylinder value $3|\rot|\delta_C/8$.

Take $W_C$ real and use mode~1 as the input ($j$) and its axial reflection, mode~2, as the test mode ($i$). In the core, $\ii\tide{U}=\tide{V}$ simplifies the interaction brackets of Appendix~\ref{sec:interaction-brackets}. Integrating the core bulk term in \eqref{eq:radial-projection} by parts gives an endpoint contribution $+\ii\rot\tide{\icoef}W_C^2/2$ at $r=1$ and a remaining integral $\ii\rot\tide{\icoef}\int_0^1 |\eignoj{V}_1-\ii\eignoj{U}_1|^2 r \,\infd r$. There is no endpoint contribution at the axis by regularity.

As was the case for the BMO inertial pair in \S\ref{sec:asymptotics-eig-BMO}, the tide moves the interface across a steep eigenmode radial-velocity gradient. Here $\partial_r\eignoj{U}_1|_{1^-}\simeq-\ii kW_C$ gives $\eignoj{g}_1|_{1^-}\simeq-\ii k\tide{\icoef}W_C/2$. The core-side test pressure $\eignoj{\Pi}_2|_{1^-}\simeq\rot W_C/k$ enters with a plus sign in \eqref{eq:radial-projection}, so the kinematic contribution is $-\ii\rot\tide{\icoef}W_C^2/2$. This cancels the bulk endpoint contribution. At fixed $\cH$, the weak BMO eigenmode flow and the small test radial velocity at the interface make the BMO and mixed stress contributions, respectively, negligible at leading order.

Using $\eignoj{V}_1\simeq-2\ii\eignoj{U}_1$, the remaining radial integral is $3W_C^2/2$ before multiplication by $\ii\rot\tide{\icoef}$. Dividing by $N_2/(2\pi)$ gives $C_{21}\simeq(9/8)\ii\rot\tide{\icoef}$ and hence the classical rate $\gamma=\psi|C_{21}|\simeq(9/16)|\rot|\ellipticity$. Subtracting the damping rate~\eqref{eq:lambda-core-asymptotic} gives
\begin{equation}
    \label{eq:core-net-growth}
    \gamma_\net \simeq \frac{9|\rot|}{16}
    \left[\ellipticity-\frac{2\delta_C}{3}
        \frac{\roc\sqrt{\noc}}{1+\roc\sqrt{\noc}}\right]
    \qquad\text{(core pair)}.
\end{equation}
This recovers the core row of \eqref{eq:net-growth-asymptotics}.

\bibliographystyle{jfm}
\bibliography{references}

\end{document}